\documentclass[journal]{IEEEtran}
\usepackage{amsmath,amssymb,amsthm,bm,mathrsfs}
\usepackage{cite}
\usepackage{booktabs}
\usepackage{graphicx}
\usepackage{tikz}
\usetikzlibrary{arrows.meta,positioning}
\usepackage{microtype}
\usepackage[hidelinks]{hyperref}
\newtheorem{theorem}{Theorem}
\newtheorem{lemma}[theorem]{Lemma}
\newtheorem{proposition}[theorem]{Proposition}
\newtheorem{corollary}[theorem]{Corollary}
\theoremstyle{definition}
\newtheorem{definition}[theorem]{Definition}
\theoremstyle{remark}
\newtheorem{remark}[theorem]{Remark}
\newcommand{\Tr}{\operatorname{Tr}}
\newcommand{\SN}{\operatorname{SN}}
\newcommand{\SR}{\operatorname{SR}}
\newcommand{\id}{\operatorname{id}}
\newcommand{\CP}{\mathrm{CP}}
\newcommand{\CPTP}{\mathrm{CPTP}}
\newcommand{\RS}{\mathrm{RS}}
\newcommand{\RP}{\mathrm{RP}}
\newcommand{\F}{F_{k}^{\RS}}
\newcommand{\E}{E_{k,\RS}}
\newcommand{\Lin}{\mathcal L_{k,B}}
\newcommand{\Lout}{\mathcal L_{k,B'}}
\newcommand{\one}{\mathrm{I}}
\newcommand{\ket}[1]{\lvert #1\rangle}
\newcommand{\bra}[1]{\langle #1\rvert}
\newcommand{\proj}[1]{\ket{#1}\!\bra{#1}}
\newcommand{\lo}{\ell_d}
\newcommand{\up}{u_d}
\DeclareMathOperator{\supp}{supp}

\allowdisplaybreaks[1]

\newcommand{\diag}{\operatorname{diag}}

\newcommand{\SD}{\mathsf D}
\newcommand{\glo}{\mathrm{g}}

\newcommand{\norm}[1]{\lVert #1\rVert}
\newcommand{\abs}[1]{\lvert #1\rvert}
\newcommand{\eps}{\varepsilon}
\newcommand{\C}{\mathbb C}

\newcommand{\test}{\mathsf P}
\newcommand{\Rk}{\mathfrak R_k}
\newcommand{\Wk}{W_k}
\newcommand{\nuk}{\nu_k}
\newcommand{\hk}{h_k}
\newcommand{\Edec}{\mathcal E}
\newcommand{\thref}[1]{Theorem~\ref{#1}}

\newcommand{\lref}[1]{Lemma~\ref{#1}}
\newcommand{\secref}[1]{Section~\ref{#1}}

\begin{document}

\title{A Resource Theory Induced by the Reduction Constraint for Bipartite States}
\author{Xian Shi\thanks{Xian Shi is with the College of Information Science and Technology, Beijing University of Chemical Technology, Beijing 100029, China (e-mail: shixian01@gmail.com).}}
\maketitle
\begin{abstract}
The positive-partial-transpose (PPT) criterion
has played a dual role in entanglement theory: it identifies
a tractable free-state relaxation and induces a class of operations under which entanglement conversion admits semidefinite
formulations. Recently, the reduction criterion extends to a dimension sensitive $k$-reduction test, providing a tractable relaxation of
states with Schmidt number at most $k$. Here we ask how this
state criterion can be promoted to an operational resource
theory of states. Unlike partial transposition,
normalized reduction is generally not involutive. Its direct
sandwich (RS) and inverse conjugation (RP) therefore define
different channel classes; only the latter supplies a composable reduction-positive-state-preserving transformation model
in general. We characterize ancillary stabilization by a two-sector theorem and derive exact semidefinite programs for state distillation with a restricted error. We also present the sufficient and necessary conditions of the conversion among the rectangular isotropic type states. Then we obtain the asymptotic fidelity exponent under the RP operations. Under a fixed error tolerance, we also obtain the largest attainable dimension of the maximally entangled states with the aid of the conditional min-entropy. At last, we consider the tasks of the formation of an arbitrary target under RP operations and the operational interpretations of the robustness under the resource theory here. The results give an operational meaning to reduction positivity and its violation while delineating the limits of transferring PPT resource theory to high-dimensional
entanglement.
\end{abstract}
\section{Introduction}\label{sec:intro}
One of the tasks of {quantum} resource theories is to characterize information-processing power relative to specified free objects and free transformations \cite{ChitambarGour2019}. Entanglement supplies a central example: local operations and classical communication (LOCC) cannot create entanglement from separable states, but deciding membership in the separable set and optimizing conversion under LOCC are difficult in general. A common method is to replace these constraints by mathematically tractable ones that still capture operationally relevant parts of entanglement theory. The choice of a relaxation is consequential: a criterion for recognizing free states can be accompanied by a compatible class of physical operations before it can answer questions about resource conversion or yield.

The positive-partial-transpose (PPT) criterion provides a paradigmatic instance of this strategy. A separable bipartite state $\rho_{AB}$ obeys $T_B(\rho_{AB})\geq0$, where $T_B$ is partial transposition on Bob's system \cite{Peres1996,Horodecki1996}. Positivity is also sufficient for separability in $2\times2$ and $2\times3$ systems, but not in general. Beyond state certification, the criterion suggests a resource theory in which PPT states are free and a physical channel $\Gamma:AB\to A'B'$ is admissible if
\[
T_{B'}\circ\Gamma\circ T_B\in\CP.
\]
Because $T_B^2=\id$, this condition guarantees preservation of PPT states, and the admissible channels compose and are stable under local identity extensions. The two simultaneous complete-positivity requirements give semidefinite descriptions of the channel constraints. This development is exemplified by Rains' semidefinite program for entanglement distillation and subsequent one-shot conversion results \cite{Rains2001,Fang2019,Regula2019}. The lesson is not that every entanglement criterion is an operational monotone, but that an appropriate compatibility condition between a criterion and physical dynamics can turn state-level positivity into a theory of information-processing tasks.

The reduction criterion is another important positive-map test for separability \cite{Horodecki1999}. Unlike partial transposition, it admits a natural integer-parameter extension with a direct interpretation in terms of entanglement dimensionality. For a positive integer $k$ and a bipartite operator $X$, write
\[
\mathcal L_{k,B}(X)=k\Tr_B(X)\otimes\one_B-X.
\]
At $k=1$ this is the ordinary reduction map on the bipartite system. Every state with Schmidt number at most $k$ satisfies
\[
\SN(\rho)\leq k\quad\Longrightarrow\quad
\mathcal L_{k,B}(\rho)\geq0.
\]
Consequently, a negative eigenvalue certifies the presence of entanglement of Schmidt number greater than $k$, although reduction positivity does not establish $\SN(\rho)\leq k$. For the $d$-dimensional maximally entangled state $\Phi_d$, one has $\mathcal L_{k,B}(\Phi_d)=(k/d)\one-\Phi_d$, making the dimensional threshold $d>k$ explicit. This threshold is the reason to study a resource extraction task with a variable target dimension rather than with a fixed two-qubit target.

This dimension-sensitive viewpoint is necessary because high-dimensional quantum systems need not possess high-dimensional entanglement. The Schmidt number measures the least maximal Schmidt rank needed in a pure-state ensemble of a mixed state \cite{Terhal2000,Sanpera2001}, and it is central to quantum communication and motivates practical certification techniques \cite{Erhard2020,Friis2019}. And a critical task is how to certify the dimensions of entangled states. PPT entangled states can have large Schmidt number \cite{Huber2018}, so the PPT test cannot resolve the full dimensional hierarchy. Recently, there are many results on the problem, such as, fidelity measurements in two bases, covariance criteria, correlation trace-norm bounds and arbitrary-basis measurements provide complementary witnesses \cite{Bavaresco2018,LiuFadel2024,TavakoliMorelli2024,LiHuberFriis2025}. Besides, Their relations to high dimensional teleportation and high dimensional distributed measurements, generalized reduction tests and their moment formulations offer another route to the certification of entanglement dimensionality \cite{shi2025,Mallick2025,Yi2026}.

The relationship between PPT and reduction positivity is worth being interpreted carefully. Since the ordinary local reduction map composed with transposition is completely positive, any PPT state is reduction-positive, and hence also $k$-reduction-positive for all $k\geq1$. The generalized test is therefore not a stronger version of PPT that detects all high-Schmidt-number states, including PPT ones. Rather, it provides a nested and computationally accessible family of relaxations of the Schmidt-number free-state sets:
\[
\mathcal S_k\subseteq\mathsf K_k,\qquad
\mathsf K_k=\{\rho\geq0:\Tr\rho=1,\ 
\mathcal L_{k,B}(\rho)\geq0\}.
\]
The resource in this work is the failure of this particular positivity constraint, not high Schmidt number itself. This distinction allows us to ask a question complementary to certification: if a state is supplied whose reduction test is violated, what can be achieved by operations with respect to the corresponding relaxed free-state set, how much of this resource can be extracted or formed, and how does the answer change when the system is enlarged? Here we answer the above problems.

A direct analogy with PPT would require the reduction sandwich $\mathcal L_{k,B'}\Gamma\mathcal L_{k,B}$ to be CP for a physical channel $\Gamma$. At $k=1$ and when the input and output Bob systems are qubits, reduction is unitarily equivalent to transposition, and this leads to precisely the completely PPT-preserving class. It is generally not an involution. The algebraic operation on the input required to undo the reduction on intermediate systems is its inverse, not another application of the same map.
We therefore distinguish two ways of extending PPT-type constraints:
\begin{align*}
	\mathrm{RP}:&\quad L_{B'}\Gamma L_B^{-1}\in\CP,\\
	\mathrm{RS}:&\quad L_{B'}\Gamma L_B\in\CP,
\end{align*}
with $\Gamma\in\CPTP$ in both cases. The first is motivated by the consistency equation
\[
L_{B'}\Gamma=\widetilde\Gamma L_B,
\qquad \widetilde\Gamma=L_{B'}\Gamma L_B^{-1}\in\CPTP.
\]
It requires the transition to be physical in both the ordinary and the reduction representation. In particular, it preserves reduction-positive states, since their transformed operators are positive, and inverse and direct coordinates cancel under sequential composition. This produces a semidefinite-representable class of free state transformations. The condition is sufficient for preservation of $\mathsf K_k$, rather than a characterization of all free-set-preserving operations. The second condition is the literal extension of the PPT sandwich, and gives a different CP test on channel objects. We show that it need not preserve the reduction-positive free-state set and need not be closed under sequential composition as a class of state transformations. The distinction extends beyond the ordinary reduction criterion: even when $k$ is fixed, the two classes differ in general, and RP need not contain all LOCC or be Schmidt-number-preserving. Hence, It should be viewed as resource theories induced by the reduction constraint, not as universal relaxations of LOCC conversion.

In this manuscript, we obtain the following results:
\begin{enumerate}
	\item We compare RP, RS, completely PPT-preserving and Schmidt-number-preserving channels, and identify the exceptional qubit equivalence and the general distinctions. A two-sector theorem characterizes complete positivity under arbitrarily large globally recomputed ancillary tests through finite conditions, including equal-weight rigidity and bounds on signalling defects. The result isolates the mathematical origin of global tensor instability and explains why ancillary stability is more restrictive than elementary RP. A higher-order extension is given in Appendix~\ref{app:superstab}.
	\item We show that robustness, weight and reduction negativity exactly characterize conversion on rectangular isotropic-type families, and we also present the necessary and sufficient conditions when the conversions between rectangular systems are valid. Furthermore, based on the above results, we address the one-shot entanglement distillation under the RP operations.
	
	\item We investigate the resource theories under the perspective of information theory. First, we obtain the variational formula of fidelity exponent at every rate for a bipartite state under RP operations, then we present the largest dimension of a maximally entangled state attained under RP under the asymptotic scenario. At last, we consider the tasks of the formation of an arbitrary target and the operational interpretations of the robustness under the resource theory here. 
\end{enumerate}

\section{Mathematical Framework and Reduction-Conjugated Channels}\label{sec:channelclasses}

\subsection{Notation and Preliminaries}
All systems are finite dimensional, and all logarithms are base two. Write $n=\dim B$, $m=\dim B'$, and $c=kn-1$, where $k\geq1$ is an integer. The generalized reduction map and its bipartite extension are
\begin{align}
 R_{k,B}(X)&=k\Tr(X)\one_B-X,\\
 \Lin(X)&=k\Tr_B(X)\otimes\one_B-X.
\end{align}
In particular,\begin{equation}\label{eq:identity}\Lin(\one)=c\one,\qquad \Tr\Lin(X)=c\Tr X.\end{equation} Let $\mathcal S_k(A:B)$ denote the states of Schmidt number at most $k$. Write $\ket{\phi_d}=d^{-1/2}\sum_{i=1}^d\ket{ii}$, $\Phi_d=\proj{\phi_d}$, and $\tau_d=(\one-\Phi_d)/(d^2-1)$ for $d\geq2$. For $c>0$, the normalized coordinate $L_B=\Lin/c$ has inverse
\begin{equation}\label{eq:inversecoord}
 \mathcal B_{k,B}(X)=k\Tr_B(X)\otimes\one_B-cX.
\end{equation}
For a channel $\Gamma$ between systems with invertible coordinates, write $\widetilde\Gamma=L_{B'}\Gamma L_B^{-1}$. The trivial Bob wire uses the identity coordinate in normalized models.

\subsection{The Direct Sandwich and Its Limitations}
\begin{definition}
	A channel $\Gamma:AB\to A'B'$ is called a $k$-reduction-sandwiched (RS) channel if
	\begin{equation}
		\Gamma\in\CPTP,\qquad \Lout\circ\Gamma\circ\Lin\in\CP.
		\label{eq:RS}
	\end{equation}
	The set of such channels is denoted by $\RS_k(AB\to A'B')$.
\end{definition}
This is a condition on a channel and not, a priori, a Schmidt-number monotonicity property. The terminology is chosen to reflect the algebraic definition.

\begin{definition}
	For output dimensions $d\times d$, define
	\begin{equation}
		\F(\rho,d)=\max_{\Gamma\in\RS_k}\Tr[\Gamma(\rho)\Phi_d].
		\label{eq:fidelity}
	\end{equation}
	For $0\leq\varepsilon<1$, define the one-shot conversion yield as
	\begin{equation}
		\E^{(1),\varepsilon}(\rho)=\log_2\sup\{d\in\mathbb N:\F(\rho,d)\geq1-\varepsilon\}.
		\label{eq:yield}
	\end{equation}
	The value $+\infty$ is allowed if the feasible target dimensions are unbounded.
\end{definition}
The maximum in \eqref{eq:fidelity} exists: the channel Choi matrices satisfying the closed semidefinite constraints form a compact set, and the constant channel preparing $\one/d^2$ is feasible for every $d$. When $d=1$, the fidelity equals one. If $k=n=1$, then $\Lin=0$ and the condition in \eqref{eq:RS} is vacuous; in this degenerate case $\F=1$ for all $d$ and the yield is infinite. Unless stated otherwise, we take $c>0$ and $d\geq2$. The unnormalized zero-map case just described belongs only to the literal RS test \eqref{eq:RS}. In the normalized resource models below, a trivial Bob wire has identity coordinate. In particular, the normalized RS and RP dynamical models have the same reduction-positive preparation restriction; the vacuous zero-map sandwich does not define that restriction.

\begin{lemma}[Choi characterization]\label{lem:choi}
	Let $J_\Gamma=\sum_{ij}\ket{i}\bra{j}\otimes\Gamma(\ket{i}\bra{j})$ be the unnormalized Choi matrix of $\Gamma$, with the first factor the input reference system. Then \eqref{eq:RS} is equivalent to
	\begin{align}
		J_\Gamma&\geq0,\qquad \Tr_{A'B'}J_\Gamma=\one_{AB},\label{eq:choicptp}\\
		(\Lin\otimes\Lout)(J_\Gamma)&\geq0.\label{eq:choirs}
	\end{align}
\end{lemma}
\begin{proof}
	The Choi identities \cite{Choi1975} give
	\begin{align*}
		\Gamma(X)&=\Tr_{AB}[J_\Gamma(X^T\otimes\one_{A'B'})],\\
		\Gamma\in\CPTP&\iff J_\Gamma\geq0,\quad
		\Tr_{A'B'}J_\Gamma=\one_{AB}.
	\end{align*}
	For $\ket\Omega=\sum_i\ket i\ket i$, self-adjointness and transposition covariance give
	\begin{equation*}
		(\id\otimes\Lin)(\proj\Omega)=(\Lin\otimes\id)(\proj\Omega).
	\end{equation*}
	Consequently,
	\begin{align*}
		J_{\Lout\circ\Gamma\circ\Lin}
		&=(\id\otimes\Lout\Gamma\Lin)(\proj\Omega)\\
		&=(\Lin\otimes\Lout)(J_\Gamma).
	\end{align*}
	Complete positivity is equivalent to \eqref{eq:choirs}.
\end{proof}

\subsection{Inverse-Reduction Conjugation}
The direct sandwich condition fails to preserve Schmidt number and is not generally composable (see the detailed proofs in Appendices~\ref{app:rsconversion}--\ref{app:rsrates}). This motivates a condition that actually preserves reduction positivity. Define the cone
\begin{equation}
	\mathcal K_k(A:B)=\{X\geq0:\Lin(X)\geq0\}.
\end{equation}
Its unit-trace slice is $\mathsf K=\{\sigma\in\mathcal K_k:\Tr\sigma=1\}$. The cone contains the cone generated by $\mathcal S_k$, but no equality is required. For $c>0$, the map $\Lin$ is invertible, with
\begin{equation}
	\Lin^{-1}(X)=\frac{k}{c}\Tr_B(X)\otimes\one_B-X.
	\label{eq:inverse}
\end{equation}
This follows directly by substitution using \eqref{eq:identity}.
For later use, write $L_B=\Lin/c$ for the trace-preserving normalized coordinate map and $L_B^{-1}=c\Lin^{-1}$. Positive scalar normalization does not change complete-positivity tests. When Bob's wire is trivial we use the identity coordinate, avoiding the singular case $k=n=1$. On composite wires, a normalized map recomputed at the combined dimension is generally different from the tensor product of normalized maps on the factors. The global convention is used for the ancillary tests and global state tensor-power results.

\begin{definition}
	For invertible input and output reduction maps, define the reduction-cone-preserving-under-conjugation class $\RP_k$ by
	\begin{equation}
		\Gamma\in\CPTP,\qquad \Lout\circ\Gamma\circ\Lin^{-1}\in\CP.
		\label{eq:RP}
	\end{equation}
\end{definition}
This condition is sufficient for $\Gamma(\mathcal K_k(A:B))\subseteq\mathcal K_k(A':B')$: if $\Lin(X)\geq0$ and $X\geq0$, then $\Gamma(X)\geq0$ and
\begin{equation}
	\Lout(\Gamma(X))=(\Lout\circ\Gamma\circ\Lin^{-1})(\Lin(X))\geq0.
\end{equation}
It is also closed under composition on the stated domain, since the intermediate inverse and direct reduction maps cancel, leaving a composition of completely positive maps. The identity channel belongs to this class. Neither observation proves preservation of the smaller Schmidt-number cone for arbitrary outputs.

\subsection{Relations Between Channel Classes}
\label{sec:relations}
Let $T_B$ denote partial transposition on $B$ in a fixed product basis. We use $\mathrm{PPT}$ for the class of CPTP maps $\Gamma$ satisfying $T_{B'}\circ\Gamma\circ T_B\in\CP$ (also called completely PPT-preserving channels) \cite{Rains2001,Regula2019}. Let $\mathrm{SNP}_k$ denote the class of channels preserving $\mathcal S_k$, without an ancillary extension requirement. The following inclusions are understood on each common input and output space; strictness and incomparability are asserted for the dimension-changing families of channels, with explicit examples below.

\begin{figure}[!t]
	\centering
	\begin{tikzpicture}[font=\small, every node/.style={align=center}]
		\draw[rounded corners=3pt,thick,fill=black!2] (-3.78,-1.02) rectangle (3.78,1.36);
		\node[anchor=north west] at (-3.65,1.25) {$\mathrm{RS}_k$};
		\fill[blue!13] (-1.16,0) ellipse (1.82 and .76);
		\fill[orange!20,opacity=.65] (1.16,0) ellipse (1.82 and .76);
		\draw[thick] (-1.16,0) ellipse (1.82 and .76);
		\draw[thick,dashed] (1.16,0) ellipse (1.82 and .76);
		\node at (-1.62,0) {$\mathrm{PPT}$};
		\node at (1.62,0) {$\mathrm{RP}_k$};
		\node[font=\scriptsize] at (0,-1.31) {(a) PPT and RP within RS};
		\begin{scope}[yshift=-3.18cm]
			\draw[rounded corners=3pt,thick,fill=black!2] (-3.78,-.94) rectangle (1.55,1.36);
			\node[anchor=north west] at (-3.65,1.25) {$\mathrm{RS}_k$};
			\fill[orange!20] (-1.65,0) ellipse (1.60 and .74);
			\fill[green!18,opacity=.7] (1.35,0) ellipse (2.15 and .77);
			\draw[thick,dashed] (-1.65,0) ellipse (1.60 and .74);
			\draw[thick,densely dotted] (1.35,0) ellipse (2.15 and .77);
			\node at (-2.03,0) {$\mathrm{RP}_k$};
			\node at (2.08,0) {$\mathrm{SNP}_k$};
			\node[font=\scriptsize] at (0,-1.22) {(b) Schmidt-number-preserving operations};
		\end{scope}
		\begin{scope}[yshift=-5.51cm]
			\fill[blue!13] (-1.04,0) ellipse (1.76 and .60);
			\fill[green!18,opacity=.7] (1.04,0) ellipse (1.76 and .60);
			\draw[thick] (-1.04,0) ellipse (1.76 and .60);
			\draw[thick,densely dotted] (1.04,0) ellipse (1.76 and .60);
			\node at (-1.60,0) {$\mathrm{PPT}$};
			\node at (1.60,0) {$\mathrm{SNP}_k$};
			\node[font=\scriptsize] at (0,-.85) {(c) PPT versus Schmidt-number preservation};
		\end{scope}
		\draw[thick,fill=black!6] (0,-7.13) ellipse (2.6 and .43);
		\node at (0,-7.13) {$\mathrm{PPT}=\mathrm{RS}_1=\mathrm{RP}_1$};
		\node[font=\scriptsize] at (0,-7.78) {(d) $k=1$, $d_B=d_{B'}=2$};
	\end{tikzpicture}
	\caption{Pairwise Venn diagrams of the operation families. (a) PPT and RP are proper subsets of RS and are incomparable. (b) $\mathrm{SNP}_k$ is incomparable with both RP and RS (the SWAP example proves the part outside RS). Intersections in each panel are nonempty; the completely depolarizing channel belongs to all four classes. The separate panels do not make claims about every possible three-way intersection or strictness on every fixed interface. (c) PPT and SNP are incomparable. (d) The special qubit equivalence.}
	\label{fig:rpppt}
\end{figure}
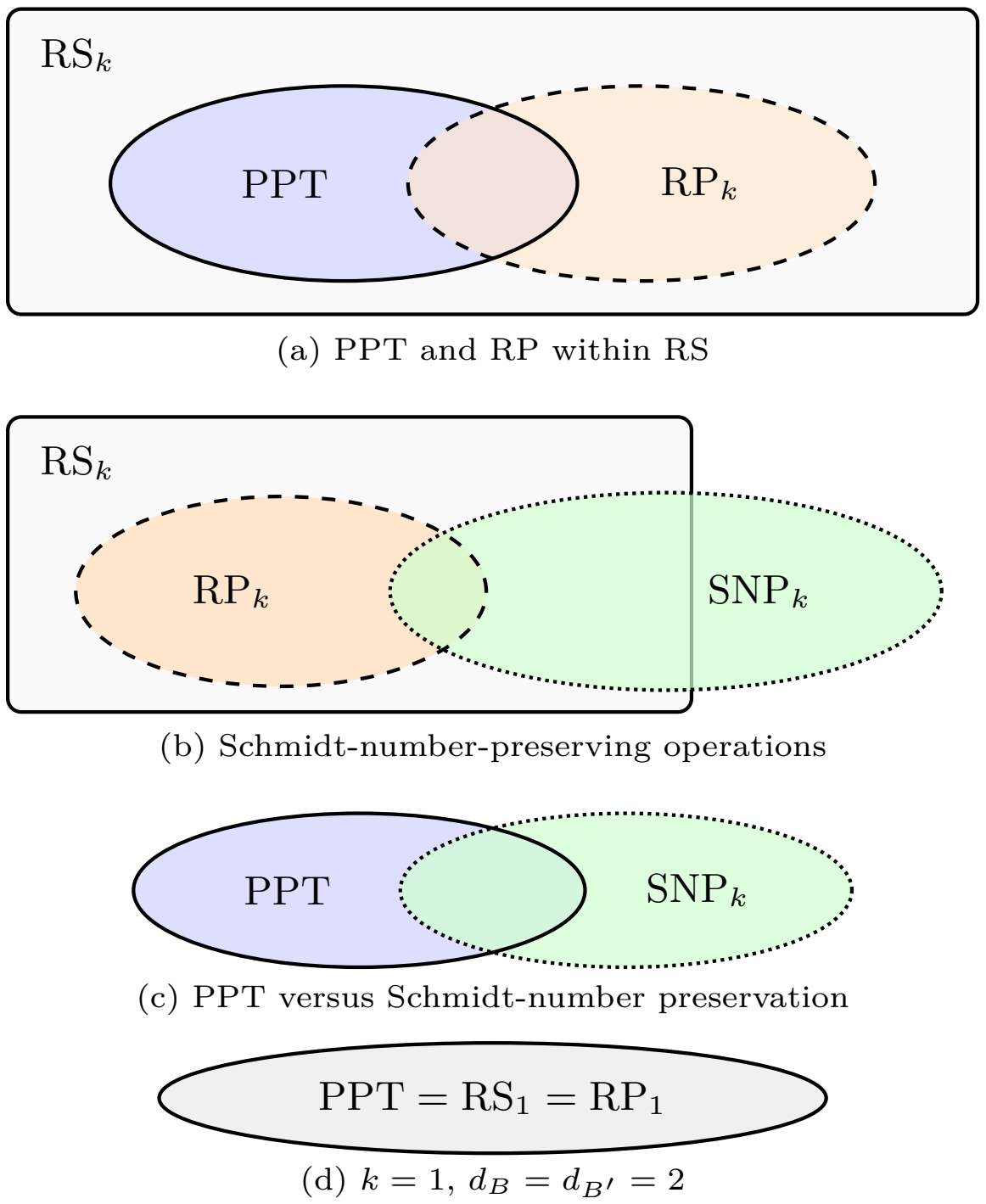

\begin{theorem}[Inclusions and qubit equivalence]\label{thm:inclusions}
	For each positive integer $k$, $\mathrm{PPT}\subseteq\RS_k$. On the domain of invertible reduction maps, $\RP_k\subseteq\RS_k$. Both inclusions are strict in general. If $k=1$ and $d_B=d_{B'}=2$, then
	\begin{equation}
		\mathrm{PPT}=\RS_1=\RP_1.
		\label{eq:qubit}
	\end{equation}
\end{theorem}
\begin{proof}
	Let $C_k(X)=k\Tr(X)\one-X^T$ and $V$ be the swap. Then
	\begin{align*}
		J_{C_k}&=k\one-V\geq0,\\
		R_k&=C_k\mathsf{trp}=\mathsf{trp} C_k.
	\end{align*}
	Writing $\mathcal C_{k,B}=\id_A\otimes C_{k,B}$ gives
	\begin{align*}
		\Lout\Gamma\Lin
		&=\mathcal C_{k,B'}(T_{B'}\Gamma T_B)\mathcal C_{k,B}\in\CP
	\end{align*}
	for every PPT channel. Moreover,
	\begin{equation}
		\Lin^2(X)=X+k(kn-2)\Tr_B(X)\otimes\one_B.
		\label{eq:Lsquare}
	\end{equation}
	Since $kn\geq2$, $\Lin^2\in\CP$, and
	\begin{equation*}
		\Lout\Gamma\Lin=(\Lout\Gamma\Lin^{-1})\Lin^2\in\CP
		\quad(\Gamma\in\RP_k).
	\end{equation*}
	For strictness set $n=3,d=k+1\leq3k-1$. Corollary~\ref{cor:counter} supplies $\Gamma\in\RS_k$ with $\Gamma(\proj{ab})=\Phi_d$. But
	\begin{align*}
		\Phi_d^{T_{B'}}&=V/d\ngeq0,\\
		\Lout(\Phi_d)&=(k/d)\one-\Phi_d\ngeq0,
	\end{align*}
	whereas $\proj{ab}$ is PPT and reduction-positive. Thus $\Gamma\notin\mathrm{PPT}\cup\RP_k$.
	
	For $k=1,n=m=2$, $R_1=\mathcal U_y\mathsf{trp}$ with $\mathcal U_y(X)=\sigma_y X\sigma_y$, and $R_1^{-1}=R_1$. In particular, for a single qubit Bob wire the normalized coordinate satisfies
	\begin{equation}
		L_B(X)=\mathcal B_{1,B}(X)=(I_A\otimes\sigma_y)T_B(X)(I_A\otimes\sigma_y)^\dagger .
		\label{eq:qubitmap}
	\end{equation}
	Hence
	\begin{align*}
		\Lout\Gamma\Lin^{-1}&=\Lout\Gamma\Lin\\
		&=\mathcal U_{B'}(T_{B'}\Gamma T_B)\mathcal U_B.
	\end{align*}
	The unitary channels $\mathcal U_B,\mathcal U_{B'}$ have CP inverses and commute with the respective partial transposes, proving equivalence.
\end{proof}

\begin{theorem}[Incomparability with Schmidt-number-preserving operations]\label{thm:incomparable}
	For every positive integer $k$, the dimension-changing families satisfy
	\begin{align}
		\RP_k&\nsubseteq\mathrm{PPT},&\mathrm{PPT}&\nsubseteq\RP_k,\\
		\RP_k&\nsubseteq\mathrm{SNP}_k,&\mathrm{SNP}_k&\nsubseteq\RP_k,\\
		\RS_k&\nsubseteq\mathrm{SNP}_k,&\mathrm{SNP}_k&\nsubseteq\RS_k,\\
		\mathrm{PPT}&\nsubseteq\mathrm{SNP}_k,&\mathrm{SNP}_k&\nsubseteq\mathrm{PPT}.
	\end{align}
	In particular, $\RP_k$ does not contain all LOCC channels.
\end{theorem}
\begin{proof}
	Let $r=k+1$, $d_A=d_B=r$, $d_C=2$, and
	\begin{equation*}
		\omega=\Phi_r^{AB}\otimes\one_C/2.
	\end{equation*}
	Since $2k\geq r$,
	\begin{equation}
		\mathcal L_{k,BC}(\omega)=
		\left(\frac{k}{r}\one_{AB}-\frac{\Phi_r}{2}\right)\otimes\one_C\geq0.
		\label{eq:padded}
	\end{equation}
	On the other hand,
	\begin{align*}
		\omega^{T_{BC}}&=V_{AB}/r\otimes\one_C/2\ngeq0,\\
		r=\SN(\Tr_C\omega)&\leq\SN(\omega)\leq r.
	\end{align*}
	The last upper bound uses the displayed product decomposition. For $\Delta=\Tr_C$, we have $\Delta\in\mathrm{LOCC}\subseteq\mathrm{PPT}\cap\mathrm{SNP}_k$, but
	\begin{equation*}
		\mathcal L_{k,B}(\Delta(\omega))=\frac{k}{r}\one-\Phi_r\ngeq0.
	\end{equation*}
	Thus $\Delta\notin\RP_k$. Conversely, the replacement $\mathcal R_\omega(X)=\Tr(X)\omega$ satisfies
	\begin{align*}
		(\mathcal L_{k,BC}\mathcal R_\omega\Lin^{-1})(X)
		&=\frac{\Tr X}{c}\mathcal L_{k,BC}(\omega),
	\end{align*}
	so $\mathcal R_\omega\in\RP_k$ by \eqref{eq:padded}. Since its product input is mapped to an NPT state with Schmidt number $r>k$, $\mathcal R_\omega\notin\mathrm{PPT}\cup\mathrm{SNP}_k$. Since RP is contained in RS, this also proves $\RS_k\nsubseteq\mathrm{SNP}_k$.
	
	For the converse noninclusion take $d_A=d_B=d_{A'}=d_{B'}=r=k+1$, and let $\mathcal W$ exchange the two parties. SWAP preserves the Schmidt rank of every pure state and hence the Schmidt number of every mixed state (apply SWAP and its inverse to arbitrary decompositions). Thus $\mathcal W\in\mathrm{SNP}_k$. On this interface,
	\begin{align*}
		\Lout\mathcal W\Lin&=(R_{k,A'}\otimes R_{k,B'})\mathcal W,\\
		J_{R_{k,A'}}&=k\one-r\Phi_r.
	\end{align*}
	The latter has eigenvalues $k-r<0$ and $k>0$, so the Choi matrix of the tensor product of two such maps has a negative eigenvalue $k(k-r)$. Since $\mathcal W$ is invertible with a CPTP inverse, the displayed sandwich cannot be CP. Hence $\mathcal W\notin\RS_k$ and, by Theorem~\ref{thm:inclusions}, $\mathcal W\notin\mathrm{PPT}$. Conversely, for each fixed $k$, there exist PPT states $\vartheta$ of Schmidt number greater than $k$ in sufficiently large local dimensions \cite{Huber2018}. A replacement channel $\mathcal R_\vartheta(X)=\Tr(X)\vartheta$ satisfies
	\begin{equation*}
		(T_{B'}\mathcal R_\vartheta T_B)(X)=\Tr(X)\vartheta^{T_{B'}}.
	\end{equation*}
	This map is CP because $\vartheta^{T_{B'}}\geq0$. Its action on a product input creates $\vartheta\notin\mathcal S_k$, so $\mathcal R_\vartheta\in\mathrm{PPT}\setminus\mathrm{SNP}_k$. The completely depolarizing channel is in all four classes, establishing the nonempty intersections depicted in Fig.~\ref{fig:rpppt}.
\end{proof}

The two theorems identify RP as a composable restriction of RS, rather than an enlargement of conventional LOCC. In particular, a reduction-positive state can cease to be reduction-positive upon discarding an uncorrelated local ancilla. The reduction-positive cone is consequently unsuitable as a direct replacement for the bounded Schmidt-number cone when all local discards are required to be free. The incomparability is already present for $k=1$.

\subsection{Failure of Tensor-Product Closure}
\begin{proposition}[Failure of tensor-product closure]\label{prop:rptensor}
	For every positive integer $k$, the family $\RP_k$ is not closed under tensor products, even for dimension-preserving channels with invertible reduction maps.
\end{proposition}
\begin{proof}
	Set $r=k+1$, $d_A=d_B=r$, and $d_C=2$. Let $\Theta_C(X)=\Tr(X)\proj0$. Then
	\begin{align*}
		\mathcal L_{k,B}\id_{AB}\mathcal L_{k,B}^{-1}&=\id_{AB},\\
		(R_{k,C}\Theta_C R_{k,C}^{-1})(X)
		&=\frac{\Tr X}{2k-1}(k\one_C-\proj0).
	\end{align*}
	Since $k\one_C-\proj0\geq0$, both maps belong to RP. However $\omega=\Phi_r\otimes\one_C/2$ satisfies \eqref{eq:padded}, while
	\begin{align*}
		\sigma&=(\id_{AB}\otimes\Theta_C)(\omega)=\Phi_r\otimes\proj0,\\
		\mathcal L_{k,BC}(\sigma)&=\frac{k}{r}\one_{AB}\otimes\one_C-\Phi_r\otimes\proj0,\\
		\bra{\phi_r,0}\mathcal L_{k,BC}(\sigma)\ket{\phi_r,0}&=k/r-1<0.
	\end{align*}
	Cone preservation implies $\id_{AB}\otimes\Theta_C\notin\RP_k$.
\end{proof}
In particular, the global tensor-power conversion problem below is not the capacity of a tensor-stable free-operation theory.

\section{A Stabilization Theorem for Two-Sector Conjugations}
\label{sec:stabilization}
We now isolate the algebraic reason for tensor instability. This section applies beyond the reduction map: let $E$ and $G$ be any idempotent CPTP maps on the input and output matrix algebras, respectively. In particular, they may be trace-preserving conditional expectations onto arbitrary finite-dimensional unital $*$-subalgebras. Let $a,b>1$ be real weights, and let $\Delta_s(X)=\Tr(X)\one_s/s$ be the completely depolarizing channel on an $s$-dimensional register. Consider the two-sector linear maps
\begin{align}
	L_{a,s}&=as(E\otimes\Delta_s)-\id,\\
	L_{b,s}'&=bs(G\otimes\Delta_s)-\id.
\end{align}
The ancillary extension here is specified explicitly; it is not $L_{a,1}\otimes\id_s$. Idempotence implies $L_{a,s}^{-1}=as(E\otimes\Delta_s)/(as-1)-\id$. The reduction family is recovered with $E(X)=\Tr_B(X)\otimes\one_B/n$, $G(X)=\Tr_{B'}(X)\otimes\one_{B'}/m$, $a=kn$ and $b=km$, where $m=d_{B'}$. In the sequel composition of linear maps is written by juxtaposition.

\begin{theorem}[Ancillary stabilization and finite tests]\label{thm:generalstab}
	For a CPTP map $\Gamma$ define $\mathcal C_s=L_{b,s}'(\Gamma\otimes\id_s)L_{a,s}^{-1}$. For $s\geq2$,
	\begin{equation}
		\mathcal C_s\in\CP\quad\Longleftrightarrow\quad K_s\in\CP,
		\label{eq:kscriterion}
	\end{equation}
	where
	\begin{align}
		K_s={}&-bsG\Gamma(\id-E)\nonumber\\
		&+\frac{s}{as-1}(bG\Gamma E-a\Gamma E).
		\label{eq:ks}
	\end{align}
	The following conditions are equivalent:
	\begin{enumerate}
		\item $\mathcal C_s\in\CP$ for all positive integers $s$;
		\item $\mathcal C_s\in\CP$ for an unbounded sequence of integers $s$;
		\item $G\Gamma E=G\Gamma$ and $(b/a)G\Gamma-\Gamma E\in\CP$.
	\end{enumerate}
	If $b<a$, no test at $s\geq2$ can pass. If $b=a$, a single test at any $s\geq2$ is equivalent to $G\Gamma=\Gamma E$ and hence to stability at every size. For arbitrary $b\geq a$, passing a test at size $s\geq2$ implies passing at every integer $1\leq t\leq s$ and the quantitative estimate
	\begin{equation}
		\|G\Gamma(\id-E)\|_\diamond
		\leq\frac{2(b-a)}{b(as-1)}.
		\label{eq:diamond}
	\end{equation}
	Here $\|\cdot\|_\diamond$ is the completely bounded trace norm.
\end{theorem}
\begin{proof}
	Put $P=E\otimes\Delta_s$. By $P^2=P$,
	\begin{align*}
		(asP-\id)^{-1}&=\frac{as}{as-1}P-\id,\\
		\mathcal C_s&=\Gamma\otimes\id_s+K_s\otimes\Delta_s,
	\end{align*}
	where $K_s$ is given by \eqref{eq:ks}. With $\Phi_s^\perp=\one-\Phi_s$, the reordered Choi matrix is
	\begin{align*}
		J_{\mathcal C_s}
		&=\left(sJ_\Gamma+\frac{J_{K_s}}s\right)\otimes\Phi_s
		+\frac{J_{K_s}}s\otimes\Phi_s^\perp.
	\end{align*}
	For $s\geq2$, orthogonality and $J_\Gamma\geq0$ give
	\begin{align*}
		J_{\mathcal C_s}\geq0
		&\iff J_{K_s}\geq0,\quad sJ_\Gamma+J_{K_s}/s\geq0\\
		&\iff J_{K_s}\geq0.
	\end{align*}
	Trace preservation gives
	\begin{equation}
		\Tr K_s(X)=\lambda_s\Tr X,\qquad
		\lambda_s=\frac{s(b-a)}{as-1}.
		\label{eq:kstrace}
	\end{equation}
	Thus $K_s\in\CP$ implies $\lambda_s\geq0$, hence $b\geq a$.
	
	For (ii)$\Rightarrow$(iii), closedness of the CP cone gives
	\begin{equation*}
		\lim_{s\to\infty}K_s/s=-bG\Gamma(\id-E)\in\CP
	\end{equation*}
	along the passing subsequence. A CP map $D$ with $\Tr D(X)=0$ for all $X$ vanishes, since $0\leq D(X)$ and $\Tr D(X)=0$ for $X\geq0$. Consequently,
	\begin{align*}
		G\Gamma(\id-E)&=0,\\
		K_s&=\frac{s}{as-1}(bG\Gamma-a\Gamma E)\in\CP.
	\end{align*}
	Conversely, (iii) implies $K_s\in\CP$ for every $s\geq1$, hence $\mathcal C_s\in\CP$; (i)$\Rightarrow$(ii) is immediate.
	
	If $a=b$, \eqref{eq:kstrace} yields
	\begin{align*}
		K_s\in\CP&\Rightarrow K_s=0,\\
		K_s(\id-E)&=-bsG\Gamma(\id-E)=0,\\
		K_s E&=\frac{as}{as-1}(G\Gamma E-\Gamma E)=0.
	\end{align*}
	Thus $G\Gamma=G\Gamma E=\Gamma E$; the converse follows from (iii).
	
	For $1\leq t\leq s$, direct expansion gives
	\begin{equation*}
		K_t=\frac ts\left(K_s+\frac{a(s-t)}{at-1}K_sE\right)\in\CP.
	\end{equation*}
	In particular $\mathcal C_1$ is CP even though the second Choi sector is absent there. Finally, $\|K_s\|_\diamond=\lambda_s$ by \eqref{eq:kstrace} and complete positivity (when $\lambda_s>0$, $K_s/\lambda_s$ is a channel). Therefore
	\begin{align*}
		\|G\Gamma(\id-E)\|_\diamond
		&=\frac{\|K_s(\id-E)\|_\diamond}{bs}\\
		&\leq\frac{2\lambda_s}{bs}
		=\frac{2(b-a)}{b(as-1)}. \qedhere
	\end{align*}
\end{proof}

The theorem removes the unbounded auxiliary dimension from the stability question and supplies a finite matrix test for each unstable extension. It requires neither a positive inverse nor an algebraic involution. For example, choosing $E,G$ to be dephasing channels gives a corresponding result for coherences relative to fixed bases, while choosing partial-trace expectations recovers the reduction setting. The equal-weight case is an intertwining characterization; it is not a claim about arbitrary invertible positive maps with more than two spectral sectors.

\begin{corollary}[Composition and tensor closure]\label{cor:generalclosure}
	Stable maps characterized by item 3 of Theorem~\ref{thm:generalstab} are closed under composition with matching intermediate idempotents and weights. They are also closed under tensor product if the idempotents are tensored and the weight ratios multiply (for instance, when weights themselves multiply).
\end{corollary}
\begin{proof}
	Write $r_i$ for the respective weight ratios, $H_1=G\Gamma_1=G\Gamma_1 E$, $H_2=F\Gamma_2=F\Gamma_2G$, $Q_1=\Gamma_1 E$, and $Q_2=\Gamma_2 G$. For composition,
	\begin{align*}
		F\Gamma_2\Gamma_1 E
		&=F\Gamma_2 G\Gamma_1 E\\
		&=F\Gamma_2 G\Gamma_1=F\Gamma_2\Gamma_1,\\
		r_1r_2F\Gamma_2\Gamma_1-\Gamma_2\Gamma_1 E
		&=r_1(r_2F\Gamma_2-\Gamma_2G)H_1\\
		&\quad+\Gamma_2(r_1H_1-Q_1)\in\CP.
	\end{align*}
	For tensor products, denote the input/output idempotents by $E_i,G_i$, and set $H_i=G_i\Gamma_i=G_i\Gamma_i E_i$, $Q_i=\Gamma_i E_i$. Then
	\begin{align*}
		&(G_1\otimes G_2)(\Gamma_1\otimes\Gamma_2)(E_1\otimes E_2)\\
		&\qquad=H_1\otimes H_2,\\
		r_1r_2H_1\otimes H_2-Q_1\otimes Q_2
		&=(r_1H_1-Q_1)\otimes r_2H_2\\
		&\quad+Q_1\otimes(r_2H_2-Q_2)\in\CP.
	\end{align*}
	Apply item 3 of Theorem~\ref{thm:generalstab}.
\end{proof}

\begin{proposition}[Strict finite-test hierarchy]\label{prop:hierarchy}
	For every $m>2$, integer $k\geq1$, and integer $S\geq2$, there exists a reduction-conjugated channel with Bob input dimension two and output dimension $m$ that passes the ancillary tests for $1\leq s\leq S$ but fails every test for $s>S$.
\end{proposition}
\begin{proof}
	Take trivial Alice input, a classical bit output, and
	\begin{align*}
		\Gamma_0(X)&=\Tr(X)\frac{\one_2}{2}\otimes\frac{\one_m}{m},\\
		\Gamma_1(X)&=\sum_{i=0}^1\bra{i}X\ket{i}\proj{i}\otimes\frac{\one_m}{m},\\
		\Gamma_\eta&=(1-\eta)\Gamma_0+\eta\Gamma_1,\quad 0\leq\eta\leq1.
	\end{align*}
	For $a=2k,b=km$, we have $G\Gamma_\eta=\Gamma_\eta$, $\Gamma_\eta E=\Gamma_0$. Put $\lambda_s=s(b-a)/(as-1)$ as in \eqref{eq:kstrace}. Thus
	\begin{align*}
		K_s&=-bs\eta(\Gamma_1-\Gamma_0)+\lambda_s\Gamma_0,\\
		K_s(\ket i\bra j)&=0\quad(i\ne j),\\
		K_s(\proj i)&=\left[\frac{\lambda_s-bs\eta}{2}\proj i\right.\\
		&\qquad\left.+\frac{\lambda_s+bs\eta}{2}\proj{1-i}\right]\otimes\frac{\one_m}{m}.
	\end{align*}
	Hence
	\begin{equation*}
		K_s\in\CP\iff\eta\leq\frac{b-a}{b(as-1)}.
	\end{equation*}
	Set $\eta=(b-a)/[b(aS-1)]$. For $s\geq2$, \eqref{eq:kscriterion} gives $\mathcal C_s\in\CP$ exactly when $s\leq S$. Nesting includes $s=1$.
\end{proof}
This example establishes that the infinite family of tests cannot generally be replaced by a fixed finite ancillary size when Bob's dimension grows. The equal-dimension single-qubit result is therefore a rigidity phenomenon rather than a generic property of finite-dimensional channel constraints.

\subsection{Higher-order extension: summary}
The same two-sector mechanism extends from ordinary channels to deterministic superchannels. The key point is that the Choi-space action of a physical superchannel is completely positive and affine-normalized on the slice of valid channel Choi operators, but it need not preserve the trace on the entire operator space. Nevertheless, the block decomposition used in Theorem~\ref{thm:generalstab} survives after replacing global trace preservation by a full-rank rigidity argument on the physical channel slice. The resulting higher-order theorem has the same algebraic content: ancillary stability is equivalent to an intertwining identity together with a CP-order inequality. We use this higher-order extension only as a structural companion to the channel-level theory, so we defer the full statement, proof, and the operational defect bound to Appendix~\ref{app:superstab}.

\subsection{Stable Reduction Channels and Conditional Entropy}\label{sec:srp}
Define $P_B(X)=\Tr_B(X)\otimes\one_B$, so $P_B=nE$. Define $\mathrm{SRP}_k$ as the family of channels for which $\Gamma\otimes\id_C$ is RP on $A:BC$ to $A':B'C$ for every finite Bob register $C$. Alice-side identity extensions pose no extra restriction because the reduction maps act on Bob alone. We restrict to $n,m\geq2$; the same theorem applies at dimension one whenever the weights exceed one.

\begin{corollary}[Finite characterization of SRP]\label{cor:srp}
	A channel is in $\mathrm{SRP}_k$ exactly when
	\begin{align}
		P_{B'}\Gamma P_B&=nP_{B'}\Gamma,\label{eq:ns}\\
		P_{B'}\Gamma-\Gamma P_B&\in\CP.\label{eq:subunital}
	\end{align}
	The class is independent of $k$, closed under composition and tensor products, and contains no channels with $m<n$. For $m=n$, testing one Bob qubit is sufficient and the conditions reduce to $G\Gamma=\Gamma E$. For a Bob-local channel alone, membership is equivalent to $\Gamma_B(\one_B)\leq\one_{B'}$.
\end{corollary}
\begin{proof}
	With $E=P_B/n$, $G=P_{B'}/m$, $a=kn$, and $b=km$,
	\begin{align*}
		G\Gamma E=G\Gamma&\iff P_{B'}\Gamma P_B=nP_{B'}\Gamma,\\
		n\big[(b/a)G\Gamma-\Gamma E\big]&=P_{B'}\Gamma-\Gamma P_B.
	\end{align*}
	Theorem~\ref{thm:generalstab} gives the characterization and equal-dimension rigidity. The ratio $m/n$ multiplies under composition and tensor product, so Corollary~\ref{cor:generalclosure} gives closure. Furthermore,
	\begin{equation*}
		\Tr[(P_{B'}\Gamma-\Gamma P_B)(X)]=(m-n)\Tr X,
	\end{equation*}
	which implies $m\geq n$ for CP difference. For a Bob-local channel, \eqref{eq:ns} holds and
	\begin{equation*}
		(P_{B'}\Gamma_B-\Gamma_B P_B)(X)
		=\Tr(X)[\one_{B'}-\Gamma_B(\one_B)].
	\end{equation*}
	This map is CP exactly when $\Gamma_B(\one_B)\leq\one_{B'}$. For Alice-local channels both constraints hold with equality.
\end{proof}

Equation~\eqref{eq:ns} is Bob-to-Alice no-signalling: writing $\mathcal{M}_A(Z)=\Tr_{B'}\Gamma(Z\otimes\one_B/n)$ defines a channel with $\Tr_{B'}\Gamma(X)=\mathcal{M}_A(\Tr_B X)$. If $m=n$, \eqref{eq:subunital} reduces to equality because the CP difference has zero trace. Together the conditions express semi-causality and conditional unitality (with Bob the uncertain system), i.e., the known conditionally unital semi-causal class in the theory of conditional majorization \cite{Brandsen2024}. In different dimensions the present condition is an unnormalized conditional subunitality in CP order, not normalized conditional unitality. For example an isometry on Bob into a strictly larger space is SRP, but the maximally mixed input becomes supported on a proper subspace and is not mapped to the maximally mixed output. The new characterization concerns how these structures emerge from the reduction-conjugation tests, not the introduction of semi-causality or conditional majorization themselves. In the same dimensions, conditional unitality and semi-causality are known; the ancillary equivalence above gives a route from a two-sector positive-map condition to them.

\begin{theorem}[Exact SRP conversion for all inputs]\label{thm:srpfid}
	Let $n\geq2$. A channel in SRP from $AB$ to a $d\times d$ target exists exactly for $d\geq n$. For every such $d$ and every density operator $\rho$,
	\begin{equation}
		\boxed{F^{\mathrm{SRP}}(\rho,d)=\frac{2^{-H_{\min}(B|A)_\rho}}{d}.}
		\label{eq:srpfid}
	\end{equation}
	The conditional min-entropy uses the convention
	\begin{align}
		2^{-H_{\min}(B|A)_\rho}
		&=\min_{Z_A\geq0}\{\Tr Z_A:\rho\leq Z_A\otimes\one_B\}\nonumber\\
		&=\max_{Q\geq0}\{\Tr(\rho Q):\Tr_B Q\leq\one_A\}.
		\label{eq:hmin}
	\end{align}
\end{theorem}
\begin{proof}
	By convexity and composition closure, the isotropic output twirl, an average of SRP product-unitary channels, preserves feasibility. For the channel $\Gamma_M$ in \eqref{eq:channel}, $P_{B'}\Gamma_M(X)=\Tr(X)\one/d$, so \eqref{eq:ns} holds. Writing $D=\Tr_B M\otimes\one_B$, the Choi matrix of $P_{B'}\Gamma_M-\Gamma_M P_B$ is
	\begin{align*}
		&(\one/d-D^T)\otimes\Phi_d\\
		&\quad+\frac{(D+(d-n-1/d)\one)^T}{d^2-1}
		\otimes(\one-\Phi_d).
	\end{align*}
	Thus the conditions are
	\begin{align*}
		0\leq M\leq\one,\quad
		(n-d+1/d)\one_A\leq\Tr_B M\leq\one_A/d.
	\end{align*}
	For $Q=dM$, the positive-operator inequality
	\begin{equation*}
		Q\leq n(\Tr_B Q)\otimes\one_B
	\end{equation*}
	(following by pinching in a basis of $B$) makes $Q\leq d\one$ redundant for $d\geq n$. For $d>n$ the lower marginal bound is automatic. For $d=n$, any $Q\geq0$ with $\Tr_B Q\leq\one_A$ admits the completion
	\begin{align*}
		Q'&=Q+(\one_A-\Tr_B Q)\otimes\one_B/n\geq Q,\\
		\Tr_B Q'&=\one_A,\qquad Q'\leq n\one.
	\end{align*}
	Hence for $d\geq n$ the optimum is
	\begin{align*}
		d F^{\mathrm{SRP}}(\rho,d)
		&=\max_{Q\geq0,\ \Tr_B Q\leq\one_A}\Tr(\rho Q)\\
		&=\min_{Z_A\geq0,\ Z_A\otimes\one_B\geq\rho}\Tr Z_A\\
		&=2^{-H_{\min}(B|A)_\rho}.
	\end{align*}
	The second equality follows by SDP duality (e.g., $Q=\one/(2n)$ is strictly feasible). The construction supplies a channel for every $d\geq n$, and Corollary~\ref{cor:srp} excludes $d<n$.
\end{proof}

The conditional min-entropy already has an operational interpretation as the optimum singlet fraction under processing on Alice \cite{Konig2009}. For $d=n$, that local optimum equals \eqref{eq:srpfid}; for $d>n$, local extraction followed by isometric embeddings scales the overlap by $n/d$. Thus even the larger stabilized class offers no advantage over this local extraction-and-embedding protocol for the maximally entangled target. This is a comparison of target conversion tasks, not equality of the channel classes.

\begin{corollary}[Exact tensor-power benchmark]\label{cor:srprate}
	Let $n=\dim B\geq2$, $N\geq1$, and $h=2^{-H_{\min}(B|A)_\rho}$. Under the globally recomputed stabilized RP convention, the admissible target dimensions are precisely $d\geq n^N$, and
	\begin{equation}
		F^{\mathrm{SRP}}(\rho^{\otimes N},d)=\frac{h^N}{d}.
		\label{eq:srptensor}
	\end{equation}
	The maximum fidelity over admissible dimensions is $(h/n)^N$. At fixed error $0\leq\varepsilon<1$, the admissible dimensions attaining fidelity at least $1-\varepsilon$ form the set
	\begin{equation}
		\left\{d\in\mathbb N:n^N\leq d\leq
		\left\lfloor\frac{h^N}{1-\varepsilon}\right\rfloor\right\}.
		\label{eq:srpwindow}
	\end{equation}
	If $h<n$, this set is empty for all sufficiently large $N$. If $h=n$, its largest element is $\lfloor n^N/(1-\varepsilon)\rfloor$.
\end{corollary}
\begin{proof}
	For a bipartite state $\xi$ write
	\begin{align*}
		h(\xi)&=\max_{Q\geq0,\ \Tr_B Q\leq\one_A}\Tr(\xi Q)\\
		&=\min_{Z\geq0,\ Z\otimes\one_B\geq\xi}\Tr Z.
	\end{align*}
	The primal feasible set is compact since $Q\leq n(\Tr_B Q)\otimes\one_B\leq n\one$, and $Q=\one/(2n)$ is strictly feasible. The dual is feasible (take a large multiple of $\one_A$), and its trace sublevel sets are compact. Both optima are attained. For two states $\xi_i$ on $A_iB_i$, choose optimal $Q_i,Z_i$ in the respective programs. Then, with tensor factors reordered as $A_1A_2:B_1B_2$,
	\begin{align*}
		Q_1\otimes Q_2&\geq0,\\
		\Tr_{B_1B_2}(Q_1\otimes Q_2)&=\Tr_{B_1}Q_1\otimes\Tr_{B_2}Q_2\\
		&\leq\one_{A_1A_2}.
	\end{align*}
	Writing $D_i=Z_i\otimes\one_{B_i}$, the dual tensor product is feasible because
	\begin{align*}
		D_1\otimes D_2-\xi_1\otimes\xi_2
		&=(D_1-\xi_1)\otimes D_2\\
		&\quad+\xi_1\otimes(D_2-\xi_2)\geq0.
	\end{align*}
	Therefore
	\begin{align*}
		h(\xi_1\otimes\xi_2)&\geq\Tr(\xi_1 Q_1)\Tr(\xi_2 Q_2)\\
		&=h(\xi_1)h(\xi_2),\\
		h(\xi_1\otimes\xi_2)&\leq\Tr(Z_1\otimes Z_2)\\
		&=h(\xi_1)h(\xi_2).
	\end{align*}
	Induction yields $h(\rho^{\otimes N})=h^N$, and $Q\leq n\one$ gives $h\leq n$. For the whole input system $A^NB^N$, Bob's dimension is $n^N$. Corollary~\ref{cor:srp} excludes every $d<n^N$; Theorem~\ref{thm:srpfid} constructs an admissible channel attaining $h^N/d$ for each $d\geq n^N$. Thus the optimum over all admissible dimensions occurs at $d=n^N$, and the fixed-error requirement is exactly $n^N\leq d\leq h^N/(1-\varepsilon)$. If $h<n$, $(h/n)^N\to0$ and the interval is eventually empty; if $h=n$, it always contains $n^N$ and its upper integer endpoint is the stated largest dimension. This uses the global stabilized class on the entire system, not an assumption that every admissible converter factors into independent copies.
\end{proof}

\section{State Resources and Exact Conversion Constraints}\label{sec:stateconversion}
\subsection{Static Resource Objects and Free Transformations}
For any system $U$, write $\mathsf D(U)=\mathsf D_U$ for its density operators. For an elementary bipartite state type $U=AB$, set $\mathsf D_U=\{\rho\geq0:\Tr\rho=1\}$ and recall the free slice $\mathsf K$ of $\mathcal K_k$. In the reference static theory the resource objects, free objects and free transformations are respectively
\begin{align}
	&\rho\in\mathsf D_U,\qquad
	\mathsf K_U=\{\rho\in\mathsf D_U:L_B(\rho)\geq0\},\label{eq:staticresource}\\
	&\mathsf{FO}(U,V)=\{\Gamma\in\CPTP(U,V):\nonumber\\[-2pt]
	&\hspace{36mm} L_{B'}\Gamma L_B^{-1}\in\CP\},\nonumber
\end{align}
where $V=A'B'$. The two simultaneous physicality constraints define free transformations; they do not claim to describe all maps preserving $\mathsf K_U$. The identity is free, and compatible free transformations compose because their normalized conjugates compose. With the identity coordinate on the trivial system, a preparation channel from that system is free exactly when it prepares an element of $\mathsf K_U$; discarding the entire state is free by trace preservation of the coordinate. This specifies a dimension-indexed state-conversion theory. The free class is not tensor closed under global recomputation (Proposition~\ref{prop:rptensor}), so arbitrary local appending or discarding of subsystems is not assumed. With labelled tensor-local coordinates replace each elementary $L_B$ by the corresponding product on the composite type. The global recomputation convention and the stabilized class remain separate, as in Section~\ref{sec:channelclasses}.

\subsection{One-Shot Extraction Fidelity}
\begin{theorem}[SDP for the conjugation condition]\label{thm:alternative}
	For $c>0$ and $d\geq2$, define $\ell_d=1-k(d^2-1)/d$ and $u_d=k/d$. The optimal fidelity under \eqref{eq:RP} is
	\begin{align}
		F_k^{\RP}(\rho,d)=\max_M\quad&\Tr(\rho M)\nonumber\\
		\text{subject to}\quad&0\leq M\leq\one,\nonumber\\
		&\lo\one\leq k\Tr_B M\otimes\one_B-cM\leq\up\one.
		\label{eq:altsdp}
	\end{align}
	For every $\rho\in\mathcal K_k$ with unit trace,
	\begin{equation}
		F_k^{\RP}(\rho,d)=\min\{1,k/d\}.
		\label{eq:RPfree}
	\end{equation}
	
	For every $d>k$, the strict inequality $F_k^{\RP}(\rho,d)>k/d$ holds if and only if $L_B(\rho)\ngeq0$.
\end{theorem}
\begin{proof}
	With $\mathcal B_{k,B}$ as in \eqref{eq:inversecoord}, $\mathcal B_{k,B}(\one)=\one$ and
	\begin{equation*}
		\mathcal B_{k,B}(M)=k\Tr_B M\otimes\one_B-cM.
	\end{equation*}
	Output isotropic twirling commutes with $\Lout$ and preserves the objective. Thus it suffices to consider the channels
	\begin{align*}
		\Gamma_M(X)&=\Tr(MX)\Phi_d+\Tr[(\one-M)X]\tau_d,\\
		J_M&=M^T\otimes\Phi_d+(\one-M)^T\otimes\tau_d,
		\qquad 0\leq M\leq\one.
	\end{align*}
	Applying the Choi transfer identity to $\Lin^{-1}$ gives
	\begin{align*}
		&c(\Lin^{-1}\otimes\Lout)(J_M)\\
		&\quad=(u_d\one-\mathcal B_{k,B}(M))^T\otimes\Phi_d\\
		&\qquad+\frac{(\mathcal B_{k,B}(M)-\ell_d\one)^T}{d^2-1}\otimes(\one-\Phi_d).
	\end{align*}
	By orthogonality of the output sectors,
	\begin{align*}
		\Gamma_M\in\RP_k&\iff0\leq M\leq\one,\quad
		\ell_d\one\leq \mathcal B_{k,B}(M)\leq u_d\one,\\
		\Tr[\Phi_d\Gamma_M(\rho)]&=\Tr(\rho M).
	\end{align*}
	This proves \eqref{eq:altsdp}. For $\rho\in\mathcal K_k$ with $\Tr\rho=1$, put $\sigma=\Gamma(\rho)$. Then
	\begin{align*}
		0\leq\Tr[\Phi_d\Lout(\sigma)]
		&=k\Tr[(\Tr_{B'}\Phi_d)\sigma_{A'}]-\Tr(\Phi_d\sigma)\\
		&=k/d-\Tr(\Phi_d\sigma).
	\end{align*}
	The bound $\min\{1,k/d\}$ is attained by $M=\min\{1,k/d\}\one$, since $\mathcal B_{k,B}(M)=M$ and $\ell_d\leq0$.
	For the converse strict witness let $d>k$, $u=k/d$, and $Z=\mathbf1_{(-\infty,0)}(L_B(\rho))$. If $L_B(\rho)\ngeq0$, choose $0<\delta\leq kd-1$ small enough that $\delta\|L_B(Z)\|_\infty\leq\min\{u,1-u\}$. Then $M=u\one-\delta L_B(Z)$ is an effect, and
	\[
	\ell_d\one\leq\mathcal B_{k,B}(M)=u\one-\delta Z\leq u\one.
	\]
	By self-adjointness, $\Tr(\rho M)=u-\delta\Tr[ZL_B(\rho)]>u$. This proves strict advantage at every nontrivial target dimension.
	
\end{proof}

\subsection{Comparison with the Genuine Schmidt-Number Fidelity}
A genuinely $k$-Schmidt-number-preserving channel satisfies $\Gamma(\mathcal S_k(A:B))\subseteq\mathcal S_k(A':B')$. For an isotropic output $\sigma=p\Phi_d+(1-p)\tau_d$, it is known that $\SN(\sigma)\leq k$ if and only if $p\leq\min\{1,k/d\}$ \cite{Terhal2000}. Hence the twirled channel in \eqref{eq:channel} is genuinely $k$-Schmidt-number-preserving if and only if
\begin{equation}
	\sup_{\SR(\ket\psi)\leq k}\bra\psi M\ket\psi\leq\min\{1,k/d\},
	\label{eq:snconstraint}
\end{equation}
where $\ket\psi$ is normalized. The output twirl is a convex mixture of local unitary channels, so imposing it does not spoil Schmidt-number preservation. Consequently maximizing $\Tr(\rho M)$ over effects satisfying \eqref{eq:snconstraint} gives the exact one-shot fidelity for this genuinely preserving class. The constraint is not asserted to be a finite SDP in general. In particular, a twirled channel satisfying \eqref{eq:RP} also satisfies \eqref{eq:snconstraint}, since $\mathcal S_k\subseteq\mathcal K_k$ and Theorem~\ref{thm:alternative} bounds its output overlap. This comparison does not establish complete Schmidt-number preservation under arbitrary ancillary extensions, which is a separate and stronger requirement.

\subsection{Resource Monotones and Conversion Bounds}
There are two sources of conversion bounds. Throughout the static extraction sections assume $n=\dim B\geq2$ unless stated otherwise, and let $c_x=kx-1$ for a Bob dimension $x\geq2$; $h_k=1+\mathfrak R_k$ and $W_k$ denote the robustness coefficient and resource weight. Preservation of $\mathsf K=\mathsf K_U$ controls convex decompositions \cite{Regula2018,TakagiRegula2019,Weight}. Trace-norm contraction of $\widetilde\Gamma$ controls the negative spectrum after reduction. These give generalized robustness $\Rk$, resource weight $\Wk$, and reduction negativity $\nuk$, defined by
\begin{align}
	\hk(\rho)&=1+\Rk(\rho)=\min\{t:\rho\leq t\sigma,\ \sigma\in\mathsf K\},
	\label{eq:robdef}\\
	\Wk(\rho)&=\min\{w\in[0,1]:\rho\geq(1-w)\sigma,\ \sigma\in\mathsf K\},
	\label{st:eq:weight}\\
	\nuk(\rho)&=\Tr[(L_B(\rho))_-]
	=\tfrac12(\norm{L_B(\rho)}_1-1).
	\label{eq:negativity}
\end{align}
For an RP channel $\Gamma$ and $\sigma\in\mathsf K$, $\Gamma(\sigma)$ is free and
\begin{align*}
	\rho\leq t\sigma&\ \Longrightarrow\ \Gamma(\rho)\leq t\Gamma(\sigma),\\
	\rho\geq(1-w)\sigma&\ \Longrightarrow\ \Gamma(\rho)\geq(1-w)\Gamma(\sigma),\\
	1+2\nuk(\Gamma(\rho))
	&=\norm{\widetilde\Gamma L_B(\rho)}_1\leq1+2\nuk(\rho).
\end{align*}
Thus $\Rk,\Wk,\nuk$ are nonincreasing. All three resource measures vanish exactly on $\mathsf K$. The robustness and weight are standard convex resource measures, here relative to the reduction-positive slice. The dimension-normalized negativity differs from the unnormalized $k$-reduction negativity of \cite{Yi2026}; no general LOCC monotonicity or global tensor additivity is assumed.

The target fidelity $F_k^{\RP}(\rho,d)$ in Theorem~\ref{thm:alternative} is the squared fidelity. Here $I$ and $\one$ both denote identity operators. We set $F_k^{\RP}(\rho,1)=1$. In what follows $u=k/d$ and $\ell=u-c_d$ whenever $d\geq2$; the range $d>k$ is the nontrivial extraction regime.

For later use, the equivalent cone program is
\begin{equation}
	1+\mathfrak R_k(\rho)=\min_{Y\geq\rho,\,L_B(Y)\geq0}\Tr Y.
	\label{eq:robustness}
\end{equation}
The witness in \thref{thm:alternative} decides whether an advantage is possible. To bound its size, the two CP constraints in \eqref{eq:altsdp} give
\begin{equation}\label{st:eq:two}
	F_k^{\RP}(\rho,d)\leq\min\{1,\ u\hk(\rho),\ u+c_d\nuk(\rho)\}
\end{equation}
for every $d>k$. Indeed, for $\rho\leq t\sigma$, $\sigma\in\mathsf K$ and $Y=L_B(\rho)$,
\begin{align*}
	\Tr(\rho M)&\leq t\Tr(\sigma M)\leq tu,\\
	\Tr(\rho M)&=\Tr[Y \mathcal B_{k,B}(M)]\\
	&\leq u\Tr Y_+-\ell\Tr Y_-=u+c_d\nuk(\rho).
\end{align*}

For completeness, if $Z$ projects onto the negative spectrum of $L_B(\rho)$, then
\[
c_n\nu_k(\rho)=-\Tr[Z\mathcal L_{k,B}(\rho)]\leq\Tr(Z\rho)\leq1.
\]
This dimension-dependent bound, together with the two inequalities above, controls the global block problem. A sharper estimate at fixed local dimensions follows below.

A general target need not have the symmetry used in \eqref{eq:channel}. Exact conversion $\rho\mapsto\omega$ can still be tested directly. With input-first Choi convention $J_\Gamma=\sum_{ij}\ket i\bra j\otimes\Gamma(\ket i\bra j)$, impose
\begin{align*}
	J_\Gamma&\geq0,\quad \Tr_{A'B'}J_\Gamma=I_{AB},\\
	(\mathcal B_{k,B}\otimes L_{B'})(J_\Gamma)&\geq0,\quad
	\Tr_{AB}[(\rho^T\otimes I)J_\Gamma]=\omega .
\end{align*}
Here $\mathcal B_{k,B}$ acts on the input reference. The Choi transfer identity uses the self-adjointness and transpose covariance of $\mathcal B_{k,B}$. The next section identifies a class of inputs and targets for which this feasibility problem reduces to three scalar comparisons. Section~\ref{sec:staticformation} treats arbitrary targets supplied with a maximally entangled source.

\section{Exact Finite-Dimensional State Conversion}\label{sec:statefinite}
\subsection{What can one infer from a single overlap?}
Suppose the only datum about an $r\times n$ input is its overlap $f$ with a maximally entangled vector occupying $r$ of Bob's $n$ levels. What fidelity can one channel guarantee for \emph{every} input consistent with $f$? This question singles out the following family and explains why we keep $r$ and $n$ separate.

For $2\leq r\leq n$ let $P=P_{r,n}$ project onto $r^{-1/2}\sum_{i=1}^r\ket{ii}$ in $\C^r\otimes\C^n$. Define
\begin{equation}\label{st:eq:rect}
	\omega_{r,n}(f)=fP+(1-f)\frac{I-P}{rn-1}.
\end{equation}
At $r=n$ these are the isotropic states. At $r<n$ the noise also occupies the unused levels of $B$. Consider the channel
\[
\mathcal C_{r,n}(X)=\Tr(PX)P+\Tr[(I-P)X]\frac{I-P}{rn-1}.
\]
It measures $\{P,I-P\}$ and prepares the normalized projector of the observed sector. For $\mathcal C=\mathcal C_{r,n}$, $\Tr_B P=I_r/r$ gives
\begin{align*}
	\mathcal C^2&=\mathcal C,\qquad
	\mathcal C P_B(X)=P_B\mathcal C(X)=\Tr(X)I_{rn}/r,\\
	L_B\mathcal C \mathcal B_{k,B}&=\mathcal C,\qquad
	\mathcal C(\rho)=\omega_{r,n}(\Tr P\rho).
\end{align*}
Thus $\mathcal C$ is RP. Its fixed states are exactly \eqref{st:eq:rect} with $0\leq f\leq1$. For $\mathcal S_f=\{\rho\in\SD(AB):\Tr(P\rho)=f\}$ we obtain
\begin{equation}\label{st:eq:guarantee}
	\max_{\Gamma\in\RP}\min_{\rho\in\mathcal S_f}
	\Tr[\Phi_d\Gamma(\rho)]=F_k^{\RP}(\omega_{r,n}(f),d).
\end{equation}
Indeed, $\omega_{r,n}(f)\in\mathcal S_f$ gives the upper bound. Prepending $\mathcal C$ to an optimal channel for this state gives the reverse bound. The same argument applies to exact formation of a specified output from every $\rho\in\mathcal S_f$. Individual inputs with further known structure can do better.

\subsection{Three constraints on exact conversion}
Every member of \eqref{st:eq:rect} has Alice marginal $I_r/r$. With $q=k/r$, the affine line is invariant under reduction,
\begin{equation}\label{st:eq:line}
	L_B(\omega_{r,n}(f))=\omega_{r,n}\big((q-f)/c_n\big).
\end{equation}
We extend \eqref{st:eq:rect} affinely to real arguments in this identity. For $r>k$ the state is free precisely when $f\leq q$. The threshold $q$ depends only on the occupied rank, whereas the scale of a violation depends on $n$ through $c_n$.

The rectangular case also shows why the Schmidt-number qualification in \secref{sec:stateconversion} matters. Let $k<r<n$ and project Bob locally onto the first $r$ levels of $\omega_{r,n}(q)$. The success probability and conditional overlap are
\[
w=q+(1-q)\frac{r^2-1}{rn-1}<1,\qquad
\frac q w>\frac kr .
\]
A local projection cannot increase Schmidt number, and a state of Schmidt number at most $k$ has overlap at most $k/r$ with $\Phi_r$ \cite{Terhal2000}. Thus $\omega_{r,n}(q)\in\mathsf K$ has Schmidt number greater than $k$. In fact $\mathcal C_{r,n}$ produces this state from the rank-$k$ maximally entangled vector on the first $k$ levels. This gives an explicit RP channel that increases Schmidt number.

To compute all three monotones, observe that $\Tr(P_{r,n}\sigma)\leq q$ for $\sigma\in\mathsf K$, by $\sigma\leq k\sigma_A\otimes I_B$. Write $\omega=\omega_{r,n}(f)$. For $f>q$, testing the two orders on $P_{r,n}$ and $I-P_{r,n}$ gives
\begin{align*}
	\omega\leq t\sigma&\ \Longrightarrow\ f\leq tq,\\
	\omega\geq(1-w)\sigma&\ \Longrightarrow\ 1-f\geq(1-w)(1-q).
\end{align*}
Both bounds are tight, since
\[
\frac{1-f}{1-q}\omega_{r,n}(q)\leq\omega\leq\frac{f}{q}\omega_{r,n}(q).
\]
Together with \eqref{st:eq:line} this yields
\begin{equation}\label{st:eq:triple}
	(\Rk,\Wk,\nuk)(\omega_{r,n}(f))
	=(f-q)_+\left(\frac1q,\frac1{1-q},\frac1{c_n}\right).
\end{equation}

\begin{theorem}[Conversion between rectangular systems]\label{st:th:rect}
	Suppose $k<r\leq n$ and $k<s\leq m$. Write $q=k/r$, $q'=k/s$. There exists an RP channel taking $\omega_{r,n}(f)$ to $\omega_{s,m}(g)$ if and only if each quantity in \eqref{st:eq:triple} is nonincreasing. Equivalently,
	\begin{align}
		g&\leq q'+(f-q)_+\lambda_*,\label{st:eq:gmax}\\
		\lambda_*&=\min\left\{\frac{q'}q,\frac{1-q'}{1-q},\frac{c_m}{c_n}\right\}.
		\label{st:eq:slope}
	\end{align}
	If $s\leq k$, every target in the family is free. If $r\leq k$, only free targets are reachable.
\end{theorem}
\begin{proof}
	For $g\leq q'$ use replacement. For $g>q'$, \eqref{st:eq:triple} gives the necessary bounds
	\[
	f>q,\qquad 0<\lambda:=\frac{g-q'}{f-q}\leq\lambda_* .
	\]
	Conversely set $P=P_{r,n}$, $P_1=P$, $P_0=I-P$ and
	$h(x)=q'+\lambda(x-q)$. Then
	\begin{align*}
		0&\leq q'-\lambda q=h(0)\leq h(1)=q'+\lambda(1-q)\leq1,\\
		\Gamma(X)&=\sum_{i=0}^1\Tr(P_iX)\,\omega_{s,m}(h(i)),\\
		\Gamma(\omega_{r,n}(f))&=\omega_{s,m}(h(f))=\omega_{s,m}(g).
	\end{align*}
	By $\mathcal B_{k,B}(P)=qI-c_nP$ and \eqref{st:eq:line},
	\begin{align*}
		\frac{q'-h(q-c_n x)}{c_m}&=\eta x,\qquad
		\eta=\lambda c_n/c_m\in[0,1],\\
		(L_{B'}\Gamma \mathcal B_{k,B})(X)
		&=\sum_{i=0}^1\Tr(P_iX)\,\omega_{s,m}(\eta i).
	\end{align*}
	Both maps measure and prepare states, hence are CPTP.
\end{proof}

Prepending $\mathcal C_{r,n}$ and appending $\mathcal C_{s,m}$ show that the right side of \eqref{st:eq:gmax} is also the largest overlap one can guarantee uniformly on $\mathcal S_f$. Each constraint can be decisive. At $k=1$, Table~\ref{st:tab:three} lists proposed conversions where exactly one monotone increases. The columns are computed directly from \eqref{st:eq:triple}. In particular the last example changes only the ambient dimension of Bob's system.

\begin{table}[t]
	\centering
	\caption{Independent obstructions to exact conversion at $k=1$. Each triple specifies the two local dimensions and the overlap.}
	\label{st:tab:three}
	\begin{tabular}{@{}ccc@{}}
		\toprule
		Source $(r,n,f)$ & Target $(s,m,g)$ & Increasing quantity\\
		\midrule
		$(2,2,1)$ & $(3,3,1)$ & Robustness\\
		$(3,3,2/3)$ & $(2,3,4/5)$ & Weight\\
		$(2,4,1)$ & $(2,2,1)$ & Negativity\\
		\bottomrule
	\end{tabular}
\end{table}

Reversing the task, suppose the desired output is $\omega_{r,n}(f)$ with $f>q$. The possible dimensions of a square maximally entangled source $\Phi_p$ are the integers $p>k$ satisfying
\begin{equation}\label{st:eq:formspec}
	p\geq rf,\qquad
	\frac{1-k/p}{kp-1}\geq \frac{f-q}{kn-1}.
\end{equation}
The weight bound is automatic because the source has weight one. When $k=1$ and the target is $\Phi_r$, the second condition becomes $p\leq r$ while the first gives $p\geq r$. Thus the only possible source dimension is $r$.

\subsection{Largest fidelity at fixed input dimensions}
We return to extraction. Taking $s=m=d>k$ in \thref{st:th:rect} gives the exact fidelity on \eqref{st:eq:rect}, since the output can always be twirled. By \eqref{st:eq:guarantee} this is also the worst-case guarantee at overlap $f$. At $f=1$ it becomes
\begin{equation}\label{st:eq:flat}
	F_k^{\RP}(P_{r,n},d)=
	\min\left\{1,\frac rd,\frac kd+\left(1-\frac kr\right)
	\frac{c_d}{c_n}\right\}
\end{equation}
for $r>k$. At $r=n=4$, $k=1$, this gives $F_1^{\RP}(\Phi_4,2)=3/4$.

For clarity, when $r=n>k$, $q=k/n$ and $d>k$, the complete isotropic-state formula is
\begin{equation}
	F_k^{\RP}(\rho_f,d)=\frac{k}{d}
	+\frac{(f-q)_+}{1-q}\left[F_k^{\RP}(\Phi_n,d)-\frac{k}{d}\right].
	\label{eq:squareiso}
\end{equation}
It follows by substituting $s=m=d$ into \eqref{st:eq:gmax}--\eqref{st:eq:slope}; the benchmark covers $d\leq k$ or $k\geq n$. The rectangular formula is strictly more informative than the square case when unoccupied Bob levels are available.

We next show that no input on the same system exceeds this value. General one-shot bounds relate fidelity to robustness and free overlap \cite{Regula2020}. Here the lower constraint on $\mathcal B_{k,B}(M)$ in \eqref{eq:altsdp} can prevent equality. The following dual bounds determine exactly when that constraint becomes redundant.

\begin{lemma}[Robustness dual]\label{st:lem:dual}
	The quantity in \eqref{eq:robdef} satisfies
	\begin{align}
		\hk(\rho)
		&=\min_{Y\geq\rho,\,L_B(Y)\geq0}\Tr Y\nonumber\\
		&=\max_{P\geq0,\,\mathcal B_{k,B}(P)\leq I}\Tr(\rho P).
		\label{eq:robdual}
	\end{align}
	If $r=\min\{\dim A,n\}>k$, every feasible $P$ satisfies
	\begin{equation}\label{st:eq:dualbound}
		P\leq (r/k)I,\qquad \mathcal B_{k,B}(P)\geq(1-r c_n/k)I.
	\end{equation}
\end{lemma}
\begin{proof}
	Substitute $Y=t\sigma$ in \eqref{eq:robdef}. By SDP duality,
	\begin{align*}
		\max_{P\geq0,\,\mathcal B_{k,B}(P)\leq I}\Tr(\rho P)
		&=\min_{Z\geq0,\,\mathcal B_{k,B}(Z)\geq\rho}\Tr Z\\
		&=\min_{Y\geq\rho,\,L_B(Y)\geq0}\Tr Y ,
	\end{align*}
	where $Y=\mathcal B_{k,B}(Z)$. Strict feasibility holds at $P=I/2$, $Z=2I$.
	
	Let $P\ket v=\norm P_\infty\ket v$ with $\norm v=1$ and Schmidt probabilities $p_1\geq\cdots\geq p_r$. Its normalized top-$k$ truncation $\ket w$ is free. Thus
	\begin{align*}
		\tfrac kr\norm P_\infty
		&\leq\norm P_\infty\sum_{i=1}^k p_i
		=\norm P_\infty\abs{\langle w|v\rangle}^2\\
		&\leq\bra wP\ket w
		=\Tr[L_B(\proj w)\mathcal B_{k,B}(P)]\leq1 .
	\end{align*}
	The Schmidt rank inequality on each spectral summand gives $P\leq rP_B(P)$. Hence
	\begin{equation*}
		\mathcal B_{k,B}(P)\geq(k/r-c_n)P\geq(1-r c_n/k)I .
		\qedhere
	\end{equation*}
\end{proof}

\begin{theorem}[Optimal fidelity and sharp threshold]\label{thm:robustness}
	Let $r=\min\{\dim A,n\}>k$. For $d>k$ the maximum of $F_k^{\RP}(\rho,d)$ over all input states is \eqref{st:eq:flat}. For every integer $d\geq1$, the untruncated identity
	\begin{equation}\label{eq:robexact}
		F_k^{\RP}(\rho,d)=\frac{k}{d}\hk(\rho)\quad
		\text{for all states on } AB
	\end{equation}
	holds if and only if
	\begin{equation}\label{st:eq:threshold}
		d(kd-1)\geq r(kn-1).
	\end{equation}
	When $r\leq k$, all states are free and \eqref{eq:robexact} holds exactly for $d\geq k$.
\end{theorem}
\begin{proof}
	Let $Z$ project onto the negative spectrum of $L_B(\rho)$. Since $\rho\leq rP_B(\rho)$,
	\begin{align*}
		\nuk(\rho)&=-\Tr[ZL_B(\rho)]
		\leq\frac{1-k/r}{c_n}\Tr(Z\rho)\leq\frac{1-k/r}{c_n},\\
		\hk(\rho)&\leq r/k \qquad\text{by \lref{st:lem:dual}}.
	\end{align*}
	Now \eqref{st:eq:two} gives \eqref{st:eq:flat} as an upper bound. Equality holds for $P_{r,n}$, also after an Alice isometry since its channel left inverse is RP.
	
	If $d c_d\geq r c_n$, then $d\geq r$. For an optimizer $P$ in \eqref{eq:robdual}, let $M=uP$. By \eqref{st:eq:dualbound},
	\begin{align*}
		0&\leq M\leq(r/d)I\leq I,\\
		\ell I&=u(1-d c_d/k)I\\
		&\leq u(1-r c_n/k)I\leq \mathcal B_{k,B}(M)\leq uI .
	\end{align*}
	Hence $u\hk(\rho)=\Tr(\rho M)\leq F_k^{\RP}(\rho,d)\leq u\hk(\rho)$.
	
	Conversely $u\hk(P_{r,n})=r/d>1$ for $d<r$. For $d\geq r$, \eqref{st:eq:flat} gives
	\begin{align*}
		F_k^{\RP}(P_{r,n},d)=r/d
		&\iff \frac{r-k}{d}\leq\frac{r-k}{r}\frac{c_d}{c_n}\\
		&\iff d c_d\geq r c_n .
	\end{align*}
	If $r\leq k$, then $\hk=1$ and $F_k=\min\{1,k/d\}$.
\end{proof}

For instance, at $k=1$ on a $2\times8$ system the smallest universal threshold is $d=5$, since $4\cdot3<14\leq5\cdot4$. If only a particular input is of interest, one can first restrict $A$ to the support of $\rho_A$ by Alice-only channels. Restricting $B$ in the same way can change the answer, as the third row of Table~\ref{st:tab:three} shows. Appendix~\ref{app:statepure} gives a smaller optimization and a spectral formula for pure inputs.

\section{Asymptotic Fidelity Exponent under Global Reduction}\label{sec:stateexponents}
For $N$ copies of the input we take a single physical channel on $A^NB^N$ with the global coordinate $L_{B^N}$ computed at dimension $n^N$. The order $k$ stays fixed. We denote the resulting fidelity by $F_N^\glo(\rho,d)=F_k^{\RP}(\rho^{\otimes N},d)$. This definition imposes a single constraint on the entire block and uses no tensor closure of RP channels.

\subsection{Comparison with a conditional hypothesis test}
In \eqref{eq:altsdp} the term $P_B(M)$ depends on $M$ only through its partial trace. This is also the quantity that controls false alarms against a state with a maximally mixed, independent Bob register. For one arbitrary input, which may already be a block, set $\pi_B=I_B/n$ and
\begin{align}
	\beta(Q)&=\sup_{\sigma\in\SD(A)}\Tr[Q(\sigma\otimes\pi_B)]
	=\norm{\Tr_B Q}_\infty/n,\nonumber\\
	\test_\rho(v)&=\max\{\Tr(\rho Q):0\leq Q\leq I,\ \beta(Q)\leq v\}.
	\label{st:eq:power}
\end{align}
Here $\test_\rho(v)$ is the largest power for detecting $\rho$ at false-alarm probability at most $v$. On $N$ copies the alternative allows any state on $A^N$, including correlations between the copies.

\begin{theorem}[One-shot comparison]\label{st:th:comparison}
	For $n\geq2$ and $d>k$, set
	\[
	t=\min\{1,d/n\},\qquad v=\frac1{ndt}=\frac1{d\min\{d,n\}} .
	\]
	Then
	\begin{equation}\label{st:eq:comparison}
		\begin{aligned}
			\max\left\{u,\tfrac14 t\test_\rho(v)\right\}
			&\leq F_k^{\RP}(\rho,d)\\
			&\leq u+2t\test_\rho(v).
		\end{aligned}
	\end{equation}
	The constants are independent of all dimensions and of $k$.
\end{theorem}
\begin{proof}
	For a feasible $Q$ in \eqref{st:eq:power}, take $M=tQ/4$. Then $0\leq M\leq I$ and
	\begin{align*}
		\Tr_B M&\leq (tnv/4)I_A=I_A/(4d),\\
		\mathcal B_{k,B}(M)&\leq kP_B(M)\leq (u/4)I,\\
		\mathcal B_{k,B}(M)&\geq -(c_n t/4)I\geq-(kd/4)I\geq\ell I ,
	\end{align*}
	since $3kd/4\geq1+k/d$. Thus \eqref{eq:altsdp} and $M=uI$ give the lower bound.
	
	Conversely, for feasible $M$ in \eqref{eq:altsdp} put $M_A=\Tr_B M=\Tr_B \mathcal B_{k,B}(M)\leq nuI_A$. Write
	\begin{align}
		S&=(kM_A-uI_A)/c_n,\nonumber\\
		T&=M-S\otimes I_B=(uI-\mathcal B_{k,B}(M))/c_n .
		\label{st:eq:split}
	\end{align}
	Using $c_n\geq kn/2$ gives
	\begin{align*}
		-u I_A/c_n&\leq S\leq u I_A,\\
		0\leq T&\leq\min\{c_d/c_n,1+u/c_n\}I\leq 2tI,\\
		\Tr_B T&=(nuI_A-M_A)/c_n\leq (2/d)I_A .
	\end{align*}
	For $Q=T/(2t)$,
	\begin{align*}
		0\leq Q&\leq I,\qquad \beta(Q)\leq1/(ndt)=v,\\
		\Tr(\rho M)&=\Tr(\rho_A S)+2t\Tr(\rho Q)\\
		&\leq u+2t\test_\rho(v).
		\qedhere
	\end{align*}
\end{proof}

The background term $S\otimes I_B$ in \eqref{st:eq:split} has score at most the free fidelity. Its removal produces both a small operator norm and a small partial trace. The ratio $d/n$ in the first constraint is responsible for the decay of fidelity at some rates below the largest achievable rate.

\subsection{The testing exponent at all rates}
At target dimension $d_N$, \thref{st:th:comparison} specifies the testing rate
\begin{equation}\label{st:eq:moving}
	x_N=-\frac1N\log v_N=\frac1N\log\!\big[d_N\min\{d_N,n^N\}\big].
\end{equation}
Thus $x_N$ can cross an endpoint of the strong converse regime, even along a sequence of targets with a well-defined rate. For $\alpha>1$, let
\begin{equation}\label{st:eq:renyi}
	\widetilde D_\alpha(\rho\Vert\sigma)=
	\frac{\log\Tr[(\sigma^{-s/2}\rho\,\sigma^{-s/2})^\alpha]}{\alpha-1},
	\qquad s=\frac{\alpha-1}{\alpha},
\end{equation}
when $\supp\rho\subseteq\supp\sigma$, with the inverse on the support. Otherwise the divergence is infinite. Put
\begin{align}
	J_\alpha&=\inf_{\sigma_A\in\SD(A)}
	\widetilde D_\alpha(\rho_{AB}\Vert\sigma_A\otimes\pi_B)
	\nonumber\\
	&=\log n-\widetilde H_\alpha^\uparrow(B|A)_\rho,
	\label{st:eq:J}\\
	\Psi_\rho(x)&=\sup_{\alpha>1}
	\frac{\alpha-1}{\alpha}(x-J_\alpha).
	\label{st:eq:psi}
\end{align}
Equation~\eqref{st:eq:J} fixes the convention for the optimized sandwiched conditional entropy. By \cite[Lem.~7]{HT}, with the subsystems exchanged, $J_\alpha$ is additive even when the optimizing Alice state on a block may be correlated.

\emph{Comparison with composite testing results.}
Write $J_1=\log n-H(B|A)_\rho$ and $J_\infty=\sup_{\alpha>1}J_\alpha$. For the present family, Hayashi and Tomamichel \cite[Th.~14]{HT} state the exponent for $0<x<J_\infty$ and point to the approach of Mosonyi and Ogawa \cite{MO} for extending the range. Fang and Hayashi \cite[Th.~32]{FH} give a general lower bound on the strong converse exponent. For a singleton i.i.d.\ null, their equality statement assumes (C1), (C3), (C5), (C6) on the alternative and differentiability of the regularized sandwiched divergence for $\alpha\geq1$. The open interval in that result specializes here to $J_1<x<J_\infty$.

To see the role of (C6), consider the alternative
\[
\mathcal B_N=\{\sigma_{A^N}\otimes\pi_B^{\otimes N}:
\sigma_{A^N}\in\SD(A^N)\}.
\]
It satisfies convexity (C1), tensor stability (C3) and permutation invariance (C5). A universal state as in \cite[eq.~(190), (C6)]{FH} on the full space $(AB)^{\otimes N}$ would have to dominate every permutation-invariant state up to a polynomial factor. This is impossible within $\mathcal B_N$ for $n>1$. Indeed, for unit vectors $\ket a,\ket b$, let $\xi_N=(\proj a\otimes\proj b)^{\otimes N}$. For any $\zeta_N\in\mathcal B_N$,
\[
\xi_N\leq g\zeta_N
\ \Longrightarrow\ 
(\proj b)^{\otimes N}\leq g I_{B^N}/n^N
\ \Longrightarrow\ g\geq n^N .
\]
Only Alice's factor varies here. We use universal domination on $A^N$ alone, as in \cite{HT}, and the multiplicativity of the false-alarm functional on product tests. Convex duality then gives a single-letter formula for every convergent sequence of testing rates, without a differentiability assumption. The unrestricted range already matters for the pure endpoint of \eqref{st:eq:rect}.

\begin{lemma}[Conditional testing power]\label{st:lem:test}
	For any finite-dimensional $\rho_{AB}$ and real $x$,
	\begin{equation}\label{st:eq:psitest}
		\lim_{N\to\infty}-\frac1N\log
		\test_{\rho^{\otimes N}}(2^{-Nx})=\Psi_\rho(x).
	\end{equation}
	The result continues to hold when $x$ is replaced on the left by any $x_N\to x$.
\end{lemma}

\begin{proof}
	Write $\rho_N=\rho^{\otimes N}$, $\beta_N=\beta_{A^N:B^N}$ and
	\[
	e_N(x)=-N^{-1}\log\test_{\rho_N}(2^{-Nx}).
	\]
	\emph{Limit and convexity.}
	The partial-trace norm in \eqref{st:eq:power} gives
	\begin{align*}
		\beta_{M+N}(Q\otimes T)&=\beta_M(Q)\beta_N(T),\\
		(M+N)e_{M+N}\left(\tfrac{Mx+Ny}{M+N}\right)
		&\leq Me_M(x)+Ne_N(y).
	\end{align*}
	At $y=x$, Fekete's lemma yields $e(x)=\lim_N e_N(x)=\inf_N e_N(x)$. Scaling $Q$ to $2^{-Nh}Q$ for $h\geq0$, and taking constant tests, gives
	\begin{gather*}
		0\leq e_N(x+h)-e_N(x)\leq h,\qquad 0\leq e_N(x)\leq x_+,\\
		\abs{e_N(x_N)-e(x)}
		\leq\abs{x_N-x}+\abs{e_N(x)-e(x)} .
	\end{gather*}
	Using block lengths $pN,qN$ and taking $N\to\infty$ gives
	\[
	e(\lambda x+(1-\lambda)y)\leq\lambda e(x)+(1-\lambda)e(y)
	\]
	for $\lambda=p/(p+q)$, then for all $\lambda\in[0,1]$ by continuity.
	
	\emph{Convex conjugate.}
	For $0<s<1$, let $\alpha=(1-s)^{-1}$ and put
	\[
	K_N(s)=\sup_{0\leq Q\leq I,\,Q\ne0}
	\frac{\Tr(\rho_N Q)}{\beta_N(Q)^s}.
	\]
	Each nonzero effect has $\beta_N(Q)>0$. Optimizing first over $x\leq-N^{-1}\log\beta_N(Q)$ gives
	\begin{equation}\label{st:eq:conjugate}
		\begin{aligned}
			e^*(s)&=\sup_{x,N}\{sx-e_N(x)\}\\
			&=\sup_N N^{-1}\log K_N(s).
		\end{aligned}
	\end{equation}
	Take $\sigma\in\mathcal B_N$ with $\supp\rho_N\subseteq\supp\sigma$. The remaining alternatives have infinite divergence and do not affect the infimum. Binary data processing \cite{FL} gives
	\begin{align*}
		\Tr(\rho_N Q)
		&\leq 2^{s\widetilde D_\alpha(\rho_N\Vert\sigma)}
		\Tr(\sigma Q)^s\\
		&\leq 2^{s\widetilde D_\alpha(\rho_N\Vert\sigma)}\beta_N(Q)^s,\\
		K_N(s)&\leq 2^{NsJ_\alpha}
		\qquad\text{by additivity of $J_\alpha$.}
	\end{align*}
	
	\emph{Matching lower bound.}
	Let $a=\dim A$, $A'\simeq A$, and let $\Pi_N$ project onto the symmetric subspace of $(AA')^{\otimes N}$. Set
	\[
	g_N=\binom{N+a^2-1}{a^2-1},\qquad
	\Omega_N=g_N^{-1}\Tr_{(A')^N}\Pi_N.
	\]
	As in \cite[Lem.~1]{HT}, for permutation-invariant $\xi$ on $A^N$ its canonical purification $\ket{v_\xi}=\operatorname{vec}\sqrt{\xi}$ satisfies
	\begin{align*}
		(U_\pi\otimes\overline U_\pi)\ket{v_\xi}
		&=\operatorname{vec}(U_\pi\sqrt{\xi}U_\pi^\dagger)=\ket{v_\xi},\\
		\proj{v_\xi}\leq\Pi_N&\ \Longrightarrow\ \xi\leq g_N\Omega_N
		.
	\end{align*}
	In particular $\Omega_N\geq I/(a^N g_N)$. For $\zeta_N=\Omega_N\otimes\pi_B^{\otimes N}$, pinch $\rho_N$ in the spectral projections of $\zeta_N$,
	\[
	\zeta_N=\sum_j z_j E_j,\qquad
	\bar\rho_N=\sum_j E_j\rho_N E_j .
	\]
	The joint spectral projections $\{P_i\}$ of $\bar\rho_N,\zeta_N$ are linearly independent and permutation invariant. Counting symmetrized words in $(an)^2$ matrix units gives
	\[
	\#\{E_j\}\leq\#\{P_i\}\leq
	h_N:=\binom{N+(an)^2-1}{(an)^2-1}.
	\]
	Write $p_i=\Tr(\rho_N P_i)=\Tr(\bar\rho_N P_i)$ and $q_i=\Tr(\zeta_N P_i)$. Symmetrizing the alternative and applying the bound on $\xi$ gives $\beta_N(P_i)\leq g_N q_i$. By pinching, $\rho_N\leq h_N\bar\rho_N$. Hence
	\begin{align*}
		h_N^{-1}2^{NsJ_\alpha}
		&\leq h_N^{-1}2^{s\widetilde D_\alpha(\rho_N\Vert\zeta_N)}\\
		&\leq\norm{\zeta_N^{-s/2}\bar\rho_N\zeta_N^{-s/2}}_\alpha\\
		&=\left(\sum_i(p_i/q_i^s)^\alpha\right)^{1/\alpha}\\
		&\leq h_N^{1/\alpha}g_N^s K_N(s).
	\end{align*}
	Since $\log(g_N h_N)=O(\log N)$, \eqref{st:eq:conjugate} yields $e^*(s)=sJ_\alpha$.
	
	\emph{Endpoints.}
	The alternative $\mu_N=I/(an)^N$ gives
	\begin{align*}
		\Tr(\rho_N Q)&\leq(an)^N\Tr(\mu_N Q)\leq(an)^N\beta_N(Q),\\
		(x-\log(an))_+&\leq e(x)\leq x_+ .
	\end{align*}
	Thus $\operatorname{dom}e^*=[0,1]$. Convexity and lower semicontinuity give $e^*(j)=\lim_{s\to j,\,0<s<1}e^*(s)$ for $j=0,1$. By biconjugacy,
	\begin{equation*}
		e(x)=\sup_{0<s<1}\{sx-sJ_{1/(1-s)}\}=\Psi_\rho(x).
		\qedhere
	\end{equation*}
\end{proof}

\emph{Why the endpoints matter.}
Return to the pure endpoint $P=P_{r,n}$ of \eqref{st:eq:rect}. For every $\sigma_A$,
\[
\Tr[P(\sigma_A\otimes\pi_B)]=1/(rn).
\]
Measuring $\{P,I-P\}$ gives $J_\alpha\geq\log(rn)$, with equality at $\sigma_A=I_r/r$. Thus $J_1=J_\infty=\log(rn)$ and the open interval above is empty. In fact, for $v\geq0$,
\begin{equation}\label{st:eq:flatpower}
	\test_{P^{\otimes N}}(v)=\min\{1,(rn)^N v\}.
\end{equation}
The uniform alternative gives the upper bound and a scaled $P^{\otimes N}$ attains it. Hence $\Psi_P(x)=(x-\log(rn))_+$. For $r=n$, \eqref{st:eq:moving} reaches $J_\infty$ at $d_N=n^N$ and exceeds it for every larger target.

\subsection{Exact decay of the optimal fidelity}
The comparison separates two effects of changing $d_N$. The prefactor $t_N$ penalizes targets smaller than $n^N$, while $v_N$ sets the cost of the test. Their exponents give the two parameters in the next result.

\begin{theorem}[Fidelity exponent]\label{st:th:exponent}
	For fixed $k\geq1$, $n\geq2$ and a state $\rho$ on $AB$, let $d_N$ be positive integers with $N^{-1}\log d_N\to R\geq0$. Set $L=\log n$, $a_R=(L-R)_+$, and $b_R=R+\min\{R,L\}$. Then
	\begin{align}
		\Edec_\rho(R)&:=\lim_{N\to\infty}
		-\frac1N\log F_N^\glo(\rho,d_N)\nonumber\\
		&=\min\{R,\ a_R+\Psi_\rho(b_R)\}.
		\label{st:eq:exponent}
	\end{align}
	In particular the exponent is independent of the fixed order $k$.
\end{theorem}
\begin{proof}
	For $R>0$, eventually $d_N>k$. Put $u_N=k/d_N$, $t_N=\min\{1,d_N/n^N\}$, $v_N=(n^Nd_Nt_N)^{-1}$ and $P_N=\test_{\rho^{\otimes N}}(v_N)$. Then
	\begin{align*}
		-N^{-1}\log u_N&\to R,\qquad -N^{-1}\log t_N\to a_R,\\
		-N^{-1}\log v_N&\to L+R-a_R=b_R,\\
		-N^{-1}\log P_N&\to\Psi_\rho(b_R)\qquad\text{by \lref{st:lem:test}}.
	\end{align*}
	With $m_N=\max\{u_N,t_N P_N\}$, \thref{st:th:comparison} gives
	\begin{align*}
		m_N/4&\leq F_N^\glo(\rho,d_N)\leq 3m_N,\\
		\Edec_\rho(R)&=\lim_N -N^{-1}\log m_N\\
		&=\min\{R,a_R+\Psi_\rho(b_R)\}.
	\end{align*}
	At $R=0$, $\min\{1,k/d_N\}\leq F_N^\glo\leq1$ gives the same formula.
\end{proof}

Since $\Psi_\rho(x)\geq0$, the exponent equals $R$ throughout $0\leq R\leq L/2$. In fact, when $0<R<L/2$, \eqref{st:eq:comparison} implies $F_N^\glo/(k/d_N)\to1$. At larger rates, the conditional entropy of the state can change the exponent. For a flat spectrum of rank $r$ inside a Bob space of dimension $n$, \eqref{st:eq:flat} on the whole block gives
\begin{equation}\label{st:eq:flatcurve}
	\Edec_{P_{r,n}}(R)=\min\{R,\max\{L-R,R-\log r,0\}\}.
\end{equation}
For $r\geq2$, substitute $\Psi_P$ from \eqref{st:eq:flatpower} into \eqref{st:eq:exponent}. Equivalently, for $R>0$ both $r^N$ and $d_N$ eventually exceed $k$, so \eqref{st:eq:flat} applies directly. For $r=1$ the state is free, and $R=0$ gives exponent zero for every rank.

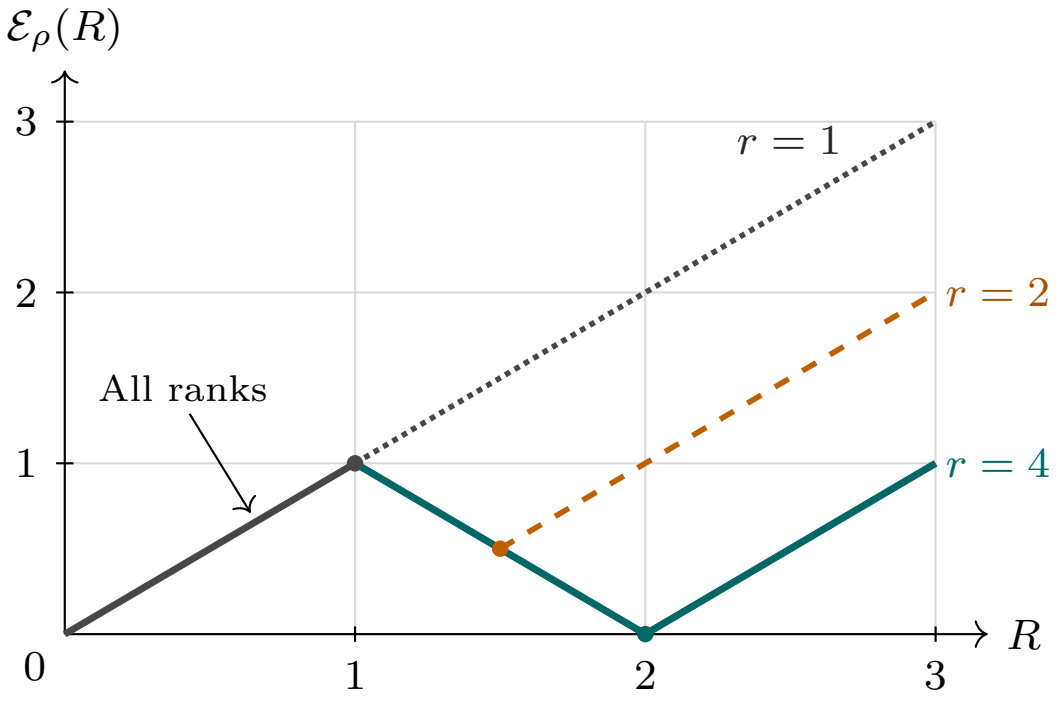
\begin{figure}[t]
	\centering
	\begin{tikzpicture}[x=1.92cm,y=1.13cm,font=\footnotesize]
		\draw[gray!30,thin] (0,0) grid[xstep=1,ystep=1] (3,3);
		\draw[->] (0,0)--(3.18,0) node[right] {$R$};
		\draw[->] (0,0)--(0,3.3) node[above] {$\Edec_\rho(R)$};
		\foreach \i in {1,2,3}{
			\draw (\i,0.045)--(\i,-0.045) node[below] {\i};
			\draw (0.03,\i)--(-0.03,\i) node[left] {\i};
		}
		\node[below left] at (0,0) {$0$};
		\draw[black!72,line width=1.3pt] (0,0)--(1,1);
		\draw[black!72,line width=1.05pt,densely dotted] (1,1)--(3,3);
		\draw[teal!80!black,line width=1.35pt] (1,1)--(2,0)--(3,1);
		\draw[orange!75!black,line width=1.05pt,dashed] (1.5,0.5)--(3,2);
		\fill[black!72] (1,1) circle(1.55pt);
		\fill[orange!75!black] (1.5,0.5) circle(1.55pt);
		\fill[teal!80!black] (2,0) circle(1.55pt);
		\node[anchor=east,black!85] at (2.74,2.89) {$r=1$};
		\node[anchor=west,orange!65!black] at (2.97,2) {$r=2$};
		\node[anchor=west,teal!80!black] at (2.97,1) {$r=4$};
		\node[anchor=west] at (0.05,1.44) {\scriptsize All ranks};
		\draw[->,thin] (.43,1.29)--(.64,.71);
	\end{tikzpicture}
	\caption{Exact exponent for a flat Schmidt spectrum in dimension $n=4$. All three curves agree up to $R=1$. Ranks two and four agree up to $R=3/2$. The rank-four curve reaches zero at $R=2$.}
	\label{st:fig:exp}
\end{figure}

At full rank $r=n$ the curve reduces to $\min\{R,|R-L|\}$. Its nonmonotonicity in Fig.~\ref{st:fig:exp} is already visible in the single-copy failure of deterministic conversion to a smaller target.

\section{Conditional Min-Entropy, Robustness and Largest Target at Fixed-Error Conversion}\label{sec:statefixed}
Conditional min-entropy plays key roles in various quantum information tasks \cite{Konig2009,buscemi2010distilling,tomamichel2011leftover,dupuis2014oneshot,tomamichel2016quantum,dupuis2020entropy}. Here we first present the relations between the conditional min-entropy and the regularized robust under the resource theory induced by the reduction constraint, then we present the largest dimension of the maximally entangled state attained under the restriction of a fixed error. 

\subsection{Regularized robustness}
The large-target branch of \thref{st:th:comparison} leads directly to conditional min-entropy. Write $\chi(\rho)=2^{-H_{\min}(B|A)_\rho}$. Recall the primal and dual programs \eqref{eq:hmin} and the tensor-product identity established in the proof of Corollary~\ref{cor:srprate}: $\chi(\rho^{\otimes N})=\chi(\rho)^N$. For any dual feasible $Q$, the Schmidt rank inequality gives $Q\leq nP_B(Q)\leq nI$. Consequently,
\begin{equation}\label{st:eq:largepower}
	\test_\rho(v)=nv\chi(\rho),\qquad 0\leq v\leq n^{-2}.
\end{equation}
Indeed, for $v>0$ the substitution $M=nvQ$ identifies the dual feasible set with the tests in \eqref{st:eq:power}. In particular, for $d\geq n^N$ the test in \thref{st:th:comparison} has power $\chi(\rho)^N/d$. We now relate this quantity to the exact robustness expression of \thref{thm:robustness}.

For a pure state with Schmidt probabilities $\{\lambda_i\}$,
\begin{equation}\label{st:eq:chipure}
	\chi(\proj{\psi})=\left(\sum_i\sqrt{\lambda_i}\right)^2 .
\end{equation}
For $z=\sum_i\sqrt{\lambda_i}$ choose $Z_A=z\diag(\sqrt{\lambda_i})$ and $\ket w=\sum_i\ket{ii}$ on the Schmidt support. Then
\begin{align*}
	\bra\psi(Z_A^{-1}\otimes I)\ket\psi&=z^{-1}\sum_i\sqrt{\lambda_i}=1,\\
	\Tr_B\proj w&\leq I_A,\qquad
	\abs{\langle w|\psi\rangle}^2=z^2=\Tr Z_A .
\end{align*}
Thus the primal and dual values in \eqref{eq:hmin} coincide at $z^2$.

\begin{proposition}\label{st:prop:chi}
	For every bipartite state with $n=\dim B\geq2$,
	\begin{equation}\label{st:eq:robchi}
		\max\{1,\chi(\rho)/k\}\leq\hk(\rho)
		\leq 1+\frac{n}{kn-1}\chi(\rho).
	\end{equation}
	Consequently, with global reduction,
	\begin{equation}\label{st:eq:reg}
		\lim_{N\to\infty}\frac1N\log\hk(\rho^{\otimes N})
		=[-H_{\min}(B|A)_\rho]_+ .
	\end{equation}
	For $R\geq\log n$ the exponent in \eqref{st:eq:exponent} is
	$R-[\log\chi(\rho)]_+$.
\end{proposition}
\begin{proof}
	For feasible $Q$ in \eqref{eq:hmin},
	\[
	\mathcal B_{k,B}(Q/k)=P_B(Q)-(c_n/k)Q\leq I .
	\]
	Thus $\hk\geq\max\{1,\chi/k\}$ by \eqref{eq:robdual}. Conversely, for $P$ feasible in \eqref{eq:robdual}, set $Z=I-\mathcal B_{k,B}(P)\geq0$. Then
	\begin{align*}
		P&=I-L_B(Z)\leq I+Z/c_n,\\
		\Tr_B(Z/n)&=I_A-(\Tr_B P)/n\leq I_A,\\
		\Tr(\rho P)&\leq1+\tfrac n{c_n}\Tr(\rho Z/n)\leq1+\tfrac n{c_n}\chi .
	\end{align*}
	For $\rho_N=\rho^{\otimes N}$, $D=n^N$ and $\chi=\chi(\rho)$,
	\[
	\max\{1,\chi^N/k\}\leq\hk(\rho_N)
	\leq1+\frac{D\chi^N}{kD-1}.
	\]
	Taking $N^{-1}\log$ gives \eqref{st:eq:reg}. For $R\geq\log n$ choose $d_N=\lceil2^{NR}\rceil\geq D$. By Theorems~\ref{thm:robustness} and~\ref{st:th:exponent},
	\begin{align*}
		\Edec_\rho(R)&=\lim_N N^{-1}\log\frac{d_N}{k\hk(\rho_N)}\\
		&=R-[\log\chi]_+ .
		\qedhere
	\end{align*}
\end{proof}

\subsection{Largest target at fixed error}
In this section, we first recall the definition of the entanglement of formation $E_F(\cdot)$ for a bipartite state $\rho_{AB},$ 
\begin{align*}
	E_F(\rho)=\min\sum_i p_i S(\mathrm{tr}_A\ket{\phi_i}\bra{\phi_i}),
\end{align*} 
where the minimum takes over all the decomposations $\{p_i,\ket{\phi_i}\}$ of $\rho_{AB}$. Next let
\[
d^\star_{N,\eps}=\max\{d\in\mathbb{N}:F_N^\glo(\rho,d)\geq1-\eps\}.
\]
The trivial target is feasible and \eqref{st:eq:two} bounds the search at fixed $N$. We make no assumption that the feasible integers form an initial segment.

\begin{theorem}[Fixed-error dichotomy]\label{thm:dichotomy}
	For $n\geq2$ and fixed $k\geq1$ the following conditions are equivalent.
	\begin{enumerate}
		\item $\chi(\rho)=n$.
		\item $E_F(\rho)=\log n$.
		\item Every unit vector in $\supp\rho$ has Bob marginal $I_B/n$.
	\end{enumerate}
	For every fixed $0\leq\eps<1$ and all sufficiently large $N$,
	\begin{equation}\label{st:eq:dstar}
		d^\star_{N,\eps}=
		\begin{cases}
			\lfloor k/(1-\eps)\rfloor,&\chi(\rho)<n,\\
			\lfloor n^N/(1-\eps)\rfloor,&\chi(\rho)=n.
		\end{cases}
	\end{equation}
	In the second case $F_N^\glo(\rho,d)=F_k^{\RP}(\Phi_{n^N},d)$ for every $N,d$. In the first, the following bound holds uniformly for $d>k$,
	\begin{equation}\label{st:eq:uniform}
		0\leq F_N^\glo(\rho,d)-\frac{k}{d}
		\leq \sqrt{\frac{k\chi(\rho)^N}{kn^N-1}} .
	\end{equation}
\end{theorem}
\begin{proof}
	\emph{Equality cases.}
	For a pure state $\psi=\proj{\psi}$, \eqref{st:eq:chipure} and the entropy bound give
	\begin{align*}
		\chi(\psi)&\leq n,\quad H(\psi_B)\leq\log n,\\
		\chi(\psi)=n&\iff\psi_B=I_B/n\iff H(\psi_B)=\log n .
	\end{align*}
	Each unit vector in $\supp\rho$ occurs in an ensemble. With the inverse on $\supp\rho$,
	\[
	\rho\geq p\psi,\qquad p=(\bra\psi\rho^{-1}\ket\psi)^{-1}>0 .
	\]
	For every ensemble $\rho=\sum_i p_i\psi_i$,
	\begin{align*}
		\chi(\rho)&\leq\sum_i p_i\chi(\psi_i)\leq n,\\
		E_F(\rho)&\leq\sum_i p_iH((\psi_i)_B)\leq\log n .
	\end{align*}
	Thus $1\Rightarrow3$ and $2\Leftrightarrow3$.
	
	Under 3, take orthonormal spectral vectors $\ket{\psi_i}=(V_i\otimes I)\ket{\phi_n}$. Polarization on $\ket{\psi_i}\pm\ket{\psi_j}$ and $\ket{\psi_i}\pm\mathrm i\ket{\psi_j}$ yields \cite{Li2012}
	\[
	\Tr_A(\ket{\psi_i}\bra{\psi_j})=(V_j^\dagger V_i)^T/n
	=\delta_{ij}I_B/n .
	\]
	For spectral weights $p_i$, $\Pi=\sum_i V_iV_i^\dagger$ and any state $\tau$ on $\C^n$, define Alice's channels
	\begin{align*}
		\mathcal V(X)&=\sum_i p_iV_i X V_i^\dagger,\\
		\mathcal W(Y)&=\sum_i V_i^\dagger Y V_i+\Tr[(I-\Pi)Y]\tau .
	\end{align*}
	Then $(\mathcal V\otimes\id)(\Phi_n)=\rho$ and $(\mathcal W\otimes\id)(\rho)=\Phi_n$. For either Alice channel $\Lambda$,
	\[
	\rho\leq Z_A\otimes I_B
	\ \Longrightarrow\
	(\Lambda\otimes\id)(\rho)\leq\Lambda(Z_A)\otimes I_B .
	\]
	By \eqref{eq:hmin}, $\chi(\rho)=\chi(\Phi_n)=n$. Both tensor powers commute with global reduction on Bob. Hence, with $D=n^N$,
	\[
	F_N^\glo(\rho,d)=F_k^{\RP}(\Phi_D,d)\qquad(\forall N,d).
	\]
	For $d\geq D>k$, \eqref{st:eq:flat} gives $F_k^{\RP}(\Phi_D,d)=D/d$. Thus $d^\star_{N,\eps}=\lfloor D/(1-\eps)\rfloor$ for $D>k$.
	
	\emph{Submaximal case.}
	For $D\leq k$ all inputs are free. For $D>k$, put $\rho_N=\rho^{\otimes N}$ and $\Delta=F_N^\glo(\rho,d)-u$. The Schmidt rank bound gives
	\[
	L_{B^N}(\rho_N)\geq-\frac{1-k/D}{c_D}\rho_N,
	\qquad\nuk(\rho_N)\leq\frac{1-k/D}{c_D}.
	\]
	By \eqref{st:eq:two}, \eqref{st:eq:robchi}, $c_d\leq kd$ and $k(D-k)\leq c_D$,
	\begin{align*}
		0\leq\Delta&\leq\min\left\{
		\frac{kD\chi(\rho)^N}{d c_D},\frac{c_d(D-k)}{D c_D}\right\},\\
		\Delta^2&\leq\frac{k\chi(\rho)^N c_d(D-k)}{d c_D^2}
		\leq \frac{k\chi(\rho)^N}{c_D}.
	\end{align*}
	For $d_0=\lfloor k/(1-\eps)\rfloor$ and $\chi(\rho)<n$,
	\begin{align*}
		F_N^\glo(\rho,d_0)&\geq\min\{1,k/d_0\}\geq1-\eps,\\
		\limsup_N\sup_{d>d_0}F_N^\glo(\rho,d)
		&\leq k/(d_0+1)<1-\eps .
	\end{align*}
	Hence $d^\star_{N,\eps}=d_0$ eventually.
\end{proof}

\section{Operational Applications to Static Resources}\label{sec:staticapplications}
In this section, we first consider  the conditions when a MES can attain a bipartite state under RP operations, then we present the operational interpretation of state robustness based on the set of $\mathsf K$.

\subsection{Exact formation of an arbitrary target}\label{sec:staticformation}
Equation~\eqref{st:eq:formspec} answers the formation question for a rectangular target. For an arbitrary target $\rho_{AB}$ with $n=\dim B\geq2$, we ask for the positive integers $p$ for which an RP channel takes $\Phi_p$ exactly to $\rho$. Free targets can be prepared for any $p$. For a nonfree target, the two monotones in \eqref{st:eq:two} give the necessary conditions
\begin{equation}\label{st:eq:formbounds}
	p\geq k\hk(\rho),\qquad
	\nuk(\rho)\leq\frac{1-k/p}{kp-1}.
\end{equation}
They follow from \eqref{st:eq:triple} applied to the source. In particular, $p>k$ and $p\leq(1+1/\nuk(\rho))/k$.

\begin{proposition}[Exact formation test]\label{thm:staticformation}
	For $p>k$, put $b=k/p$, $a=b-c_p$ and $Y=L_B(\rho)$,then
	\begin{equation}\label{eq:staticformation}
		\Psi_p\xrightarrow{\text{RP}}\rho \Leftrightarrow	aY+(1-a)Z\geq0, bY+(1-b)Z\geq0 .
	\end{equation}
	where $\sigma$ is a state with $Z=L_B(\sigma)$.
	
	Every state is reachable from $\Phi_n$. More generally every $p$ with $\SN(\rho)\leq p\leq n$ suffices, where $\SN$ denotes Schmidt number.
\end{proposition}
\begin{proof}
	The input twirl fixes $\Phi_p$. Write $\Pi=\Phi_p$, $\Pi^\perp=I-\Pi$. The twirled channel satisfies
	\begin{align*}
		\Gamma(X)&=\Tr(\Pi X)\rho+\Tr(\Pi^\perp X)\sigma,\\
		\mathcal B_{k,B_{\rm in}}(\Pi)&=a\Pi+b\Pi^\perp,\\
		J_{L_B\Gamma \mathcal B_{k,B_{\rm in}}}
		&=\Pi^T\otimes[aY+(1-a)Z]\\
		&\quad+(\Pi^\perp)^T\otimes[bY+(1-b)Z].
	\end{align*}
	Thus CP is equivalent to \eqref{eq:staticformation}. With $C_x=xY+(1-x)Z$,
	\[
	Z=(bC_a-aC_b)/(b-a)\geq0.
	\]
	
	For $\SN(\rho)\leq p\leq n$ use convexity. For each pure component take an isometry $V:\C^p\to B$ and $T:\C^p\to A$ with
	\[
	\ket\psi=(T\otimes V)\ket{\phi_p},\qquad \Tr(T^\dagger T)=p.
	\]
	For the $p^2$ Weyl unitaries $U_j$, set $A_j=T\overline U_j/p$, $K_j=A_j\otimes VU_j$. Then
	\begin{align*}
		\sum_j A_j^\dagger A_j
		&=p^{-2}\sum_j U_j^T T^\dagger T\overline U_j=I_p,\\
		\sum_j K_j^\dagger K_j&=I_{p^2},\qquad
		K_j\ket{\phi_p}=p^{-1}\ket\psi .
	\end{align*}
	For $\Gamma(X)=\sum_j K_j X K_j^\dagger$ and $X_A=\Tr_{B_{\rm in}}X$,
	\begin{align*}
		\Tr_B\Gamma(X)&=\sum_j A_j X_A A_j^\dagger,\\
		(P_B\Gamma-\Gamma P_{B_{\rm in}})(X)
		&=\sum_j A_j X_A A_j^\dagger\otimes(I_B-VV^\dagger).
	\end{align*}
	The first identity gives $P_B\Gamma P_{B_{\rm in}}=pP_B\Gamma$ and the second gives a CP difference. Apply \eqref{eq:ns}--\eqref{eq:subunital} for $p\geq2$. For $p=1$ use free replacement. Finally $\SN(\rho)\leq n$.
\end{proof}
Thus a nonfree target always has a finite formation dimension. Its minimum is between $\lceil k\hk(\rho)\rceil$ and $\SN(\rho)$, and \eqref{eq:staticformation} decides all candidates in this interval. The upper cutoff in \eqref{st:eq:formbounds} is useful for the different question of listing every feasible source dimension.

\subsection{State Robustness and Its Operational Interpretation}\label{sec:statictesting}
For an effect $0\leq E\leq\one$, define its free acceptance benchmark
\begin{equation}
	b(E)=\max_{\sigma\in\mathsf K}\Tr(E\sigma).
\end{equation}
The full-rank maximally mixed state belongs to $\mathsf K$, so $b(E)>0$ for every nonzero positive $E$.

\begin{proposition}[Exact static testing advantage]\label{thm:staticgame}
	For every state $\rho$,
	\begin{align}
		&\max_{0\ne E,\ 0\leq E\leq\one}
		\frac{\Tr(E\rho)}{b(E)}\\
		&=1+\mathfrak R_k(\rho)\nonumber\\
		&=\frac d k F_k^{\RP}(\rho,d),\quad
		d\geq\max\{k,n,2\}.
		\label{eq:staticgame}
	\end{align}
	The sufficient condition on $d$ is independent of Alice's dimension; the exact universal threshold at fixed dimensions is \eqref{st:eq:threshold}. An optimal effect exists. The same value is the supremum of the advantage in equiprobable classical-label discrimination using $\rho$, relative to the best input in $\mathsf K$, over the erasure experiments defined below.
\end{proposition}
\begin{proof}
	The conic dual of \eqref{eq:robustness} gives
	\begin{align*}
		1+\mathfrak R_k(\rho)
		&=\max_{P\geq0}\{\Tr(P\rho):\Tr(P\sigma)\leq1\ \forall\sigma\in\mathsf K\}.
	\end{align*}
	Indeed the primal is $\min\{\Tr Y:Y\in\operatorname{cone}(\mathsf K),\ Y\geq\rho\}$; a large scalar $Y$ is strictly feasible. For $E\ne0$, $P=E/b(E)$ is feasible. Conversely an optimal nonzero $P_*$ has $b(P_*)=1$ and $E_*=P_*/\|P_*\|_\infty$ is an effect. This proves the first equality; the second is \eqref{eq:robexact}.
	
	For $M\geq2$ labels, let the unknown channel, with uniform label $j$, be
	\begin{equation*}
		\mathcal A_j(X)=\Tr(EX)\proj j+\Tr[(\one-E)X]\proj e,
	\end{equation*}
	where $\ket e$ is orthogonal to all label states. The optimal output measurement on this fixed input gives
	\begin{align*}
		p_M(\rho)&=\frac1M+\left(1-\frac1M\right)\Tr(E\rho),\\
		p_M^{\rm free}&=\frac1M+\left(1-\frac1M\right)b(E).
	\end{align*}
	Consequently $p_M(\rho)/p_M^{\rm free}\leq1+\mathfrak R_k(\rho)$, and for $E_*$,
	\begin{equation*}
		\lim_{M\to\infty}\frac{p_M(\rho)}{p_M^{\rm free}}=1+\mathfrak R_k(\rho).
	\end{equation*}
\end{proof}
General robustness--discrimination duality is established in \cite{TakagiRegula2019,TakagiDiscrimination2019}. Equation~\eqref{eq:staticgame} identifies its precise conversion counterpart for inverse-reduction conjugation, with the exact fixed-input-dimension universal threshold specified by Theorem~\ref{thm:robustness}. The experiment uses a physical measurement of a single effect on the supplied state, not an assumed ability to implement a nonpositive map. No optimization over correlated extra input states is included in this benchmark.

\section{Conclusion}\label{sec:conclusion}
In this manuscript, we have constructed reduction-induced resource theories by specifying free objects, admissible transformations,
monotones and conversion tasks under the resource theory of state. First we presented the relations among RP, RS and PPT operations, and also we showed the stabilization theorem for two-sector linear maps. Next we presented the sufficient and necessary conditions of the conversions among the set of a class of states. At last, we presented a series of results on the resource under the perspective of information theory. First we obtained the asymptotic fidelity exponent under the global RP operations, then we presented the relations between the conditional min-entropy, the generalized robustness, the maximally entangled dimensions of output systems under a fixed error. Finally, we presented the necessary and sufficient condition on the tasks of the formation of an arbitrary target, and the operational interpretations of the robustness of $\mathsf{K}$. We hope that the results here
can stimulate further progresses on the study of high dimensional entanglement states.
\section{Acknowledgements}
This work was supported by the National Natural Science Foundation of China (Grant No.12301580).

The original research ideas, formulation of the prob-
lem, and conceptual framework of this work were devel-
oped by the authors. ChatGPT (OpenAI, GPT-6.2) was
used under the authors’ guidance to assist with mathe-
matical derivations of the examples, refinement of proofs,
numerical verification, preparation of figures, and lan-
guage editing. The authors take full responsibility for
the validity of the theoretical results, the accuracy of the
manuscript, and its scientific integrity.
\bibliographystyle{IEEEtran}
\bibliography{ref}
\appendices

\section{Pure-state extraction}\label{app:statepure}

When the full Schmidt spectrum is known, one can improve on a guarantee based only on the overlap in \eqref{st:eq:guarantee}. We reduce \eqref{eq:altsdp} to the Schmidt basis and evaluate the robustness in \thref{thm:robustness}.

\subsection{Schmidt-basis optimization}
\begin{theorem}[Schmidt-basis SDP]\label{thm:puresdp}
	Let $\ket{\psi}=\sum_{i=1}^r v_i\ket{ii}$, with positive real Schmidt amplitudes $v_1\geq\cdots\geq v_r$ and $n=\dim B$. For $d>k$ the fidelity is the maximum of $v^\dagger X v$ under the constraints
	\begin{equation}\label{st:eq:schmidt}
		\begin{aligned}
			0&\leq X\leq I_r,\qquad 0\leq y_i\leq1,\\
			\ell I_r&\leq k\diag(a)-c_n X\leq uI_r,\\
			\ell&\leq kX_{ii}+(1-k)y_i\leq u,\\
			a_i&=X_{ii}+(n-1)y_i .
		\end{aligned}
	\end{equation}
\end{theorem}
\begin{proof}
	Average over paired local phases fixing $\ket{ii}$, with independent phases on unmatched labels. On the occupied Alice rows,
	\begin{align*}
		M&=\sum_{i,j\leq r}X_{ij}\ket{ii}\bra{jj}
		+\sum_{i\leq r,\,j\ne i}z_{ij}\proj{i,j},\\
		a_i&=X_{ii}+\sum_{j\ne i}z_{ij},\qquad
		y_i=\frac1{n-1}\sum_{j\ne i}z_{ij},\\
		\ell&\leq ka_i-c_n z_{ij}\leq u .
	\end{align*}
	Averaging over $j\ne i$ preserves the bounds,
	\begin{align*}
		\ell&\leq ka_i-c_ny_i=kX_{ii}+(1-k)y_i\leq u .
	\end{align*}
	The paired block of $\mathcal B_{k,B}(M)$ is $k\diag(a)-c_nX$. Conversely set $z_{ij}=y_i$ and all unoccupied rows to zero.
\end{proof}

For $k=1$, $d\geq r$ and $d(d-1)\geq(n-1)r$, one has
\[
F_k^{\RP}(\proj{\psi},d)=(\textstyle\sum_i v_i)^2/d .
\]
Indeed $\abs{X_{ij}}\leq\sqrt{X_{ii}X_{jj}}\leq1/d$. For $\mathbf e=(1,\dots,1)^T$, the choice $X=\mathbf e\mathbf e^\dagger/d$, $y_i=0$ attains the bound since
\[
\norm X_\infty=r/d\leq1,\qquad
\frac{1-(n-1)r}{d}\geq\ell .
\]

\begin{proposition}[Pure-state robustness]\label{thm:waterfill}
	A pure state with $r\leq k$ has zero reduction robustness. For $r>k$ there is a unique $\theta>0$ solving $\sum_i\min\{1,v_i/\theta\}=k$. With $j=\#\{i:v_i>\theta\}$,
	\begin{align}
		1+\Rk(\proj{\psi})&=\sum_i\max\{v_i^2,\theta v_i\}\nonumber\\
		&=\sum_{i\leq j}v_i^2+\frac{(\sum_{i>j}v_i)^2}{k-j} .
		\label{st:eq:specform}
	\end{align}
\end{proposition}
\begin{proof}
	For $r\leq k$ the input is free. Suppose $r>k$. For feasible $Y$ in \eqref{eq:robdual} set $a_i=\bra iY_A\ket i$. Taking a partial trace and compressing to $\operatorname{span}\{\ket{ii}\}$ give
	\begin{align*}
		Y_A&\geq\diag(v_i^2)\ \Longrightarrow\ a_i\geq v_i^2,\\
		k\diag(a)&\geq vv^\dagger
		\ \Longleftrightarrow\ \sum_i v_i^2/a_i\leq k .
	\end{align*}
	Conversely, choose $j(i)\ne i$ and put
	\[
	Y=\proj\psi+\sum_i(a_i-v_i^2)\proj{i,j(i)} .
	\]
	The paired block of $kY_A\otimes I_B-Y$ is $k\diag(a)-vv^\dagger\geq0$. The other entries on occupied rows are diagonal and at least $(k-1)a_i+v_i^2\geq0$. This construction attains the trace lower bound $\Tr Y\geq\sum_i a_i$. Thus
	\[
	\hk(\proj\psi)=\min\left\{\sum_i a_i:a_i\geq v_i^2,\
	\sum_i v_i^2/a_i\leq k\right\}.
	\]
	The continuous function $\sum_i\min\{1,v_i/\theta\}$ decreases strictly from $r$ to $0$ on $[\min_i v_i,\infty)$. At its unique level $k$,
	\begin{align*}
		a_i^*&=\max\{v_i^2,\theta v_i\}
		=\operatorname*{arg\,min}_{a\geq v_i^2}(a+\theta^2v_i^2/a),\\
		\sum_i v_i^2/a_i^*&=j+\theta^{-1}\sum_{i>j}v_i=k .
	\end{align*}
	For every feasible $a$,
	\begin{align*}
		\sum_i a_i&\geq\sum_i(a_i+\theta^2v_i^2/a_i)-k\theta^2\\
		&\geq\sum_i(a_i^*+\theta^2v_i^2/a_i^*)-k\theta^2
		=\sum_i a_i^* .
	\end{align*}
	Substitute $\theta=(\sum_{i>j}v_i)/(k-j)$ to obtain \eqref{st:eq:specform}.
\end{proof}
The spectral expression agrees with the known pure-state robustness against Schmidt number at most $k$ \cite{Johnston2018}. Here it follows from the weaker reduction cone. Theorem~\ref{thm:robustness} converts it into the exact fidelity at every $d$ satisfying \eqref{st:eq:threshold} with the Schmidt rank as $r$, by first compressing Alice to her occupied space when $r>k$. For $r\leq k$ the free benchmark applies.

\section{Higher-Order Stabilization of Superchannels}\label{app:superstab}
We next generalize the two-sector argument to physical transformations of channel objects. It is important that a deterministic superchannel is not necessarily a trace-preserving map on its entire Choi operator space. A proof based on global Choi-space trace preservation would incorrectly exclude valid pre-processing with nonmaximally mixed inputs. We replace that assumption by normalization on the affine channel slice and use a full-rank physical channel to obtain rigidity.

Let $X,Y$ be process types. Let $\mathscr{E}:X\to X$ and $\mathscr{G}:Y\to Y$ be idempotent deterministic superchannels, with Choi-linear actions $\mathsf{E}=\mathsf{S}_{\mathscr{E}}$ and $\mathsf{G}=\mathsf{S}_{\mathscr{G}}$. Thus $\mathsf{E}^2=\mathsf{E}$ and $\mathsf{G}^2=\mathsf{G}$. Their actions need not be TP on the entire Choi spaces. Examples include postcomposition with a conditional expectation and precomposition with a fixed idempotent channel. In particular, precomposing a qubit-to-qubit channel by reset to $|0\rangle$ has normalized Choi action $\widehat{J}\mapsto\one_2\otimes\langle0|\widehat{J}|0\rangle$ (the matrix element is on the input wire). This action is CP and preserves the channel slice but doubles the trace of a unit-trace operator supported entirely on the input label $0$. Let $\mathscr{S}:X\to Y$ be a deterministic superchannel with Choi action $\mathsf{S}=\mathsf{S}_{\mathscr{S}}$. Let $Z$ be a spectator process type of Choi Hilbert-space dimension $s=\dim Z_0\dim Z_1$. The replacement superchannel $\mathscr{D}_s$ prepares the depolarizing channel on $Z$ using a fixed maximally mixed input and discarding its output. Its Choi action is $\mathsf{D}_s(X)=\Tr(X)\one_s/s$. For arbitrary spectator states $Z_0$ is trivial and any integer $s$ is available. Define
\begin{align}
	\mathsf{L}_{a,s}&=as(\mathsf{E}\otimes\mathsf{D}_s)-\id,\\
	\mathsf{L}_{b,s}'&=bs(\mathsf{G}\otimes\mathsf{D}_s)-\id,\\
	\mathsf{C}_s&=\mathsf{L}_{b,s}'(\mathsf{S}\otimes\id_{\mathrm{Choi}(Z)})\mathsf{L}_{a,s}^{-1},
	\label{dyn:eq:superglobal}
\end{align}
where $a,b>1$ and $\id_{\mathrm{Choi}(Z)}$ is the identity on the spectator Choi space (the Choi action of the identity superchannel on $Z$). This is a specified two-sector process-coordinate family. It includes output reduction on channel Choi spaces as a special case, but it is not the globally recomputed product of independent input and output reduction coordinates. Its tensor extension convention is part of the definition.

On the affine TP slice, $\mathsf{L}_{a,s}/(as-1)$ and its inverse preserve that slice because they are affine combinations of maps preserving it. The same is true of $\mathsf{L}_{b,s}'/(bs-1)$. Thus $\mathsf{C}_s$ is CP exactly when its positively normalized version $(as-1)\mathsf{C}_s/(bs-1)$ represents a deterministic superchannel. This connects the Choi-space positivity test to physical higher-order operations rather than to an arbitrary CP operator map.

\begin{theorem}[Two-sector stabilization of deterministic superchannels]\label{dyn:thm:superstab}
	For $s\geq2$ define
	\begin{align}
		\mathsf{K}_s={}&-bs\mathsf{G}\mathsf{S}(\id-\mathsf{E})\nonumber\\
		&+\frac{s}{as-1}(b\mathsf{G}\mathsf{S}\mathsf{E}-a\mathsf{S}\mathsf{E}).
		\label{dyn:eq:superK}
	\end{align}
	The normalized Choi-space map in \eqref{dyn:eq:superglobal} represents a physical deterministic superchannel if and only if $\mathsf{K}_s$ is CP in its Choi-space action. The following are equivalent:
	\begin{enumerate}
		\item it is a physical deterministic superchannel for every spectator process type;
		\item it is physical for a sequence of spectator dimensions tending to infinity;
		\item $\mathsf{G}\mathsf{S}\mathsf{E}=\mathsf{G}\mathsf{S}$ and $(b/a)\mathsf{G}\mathsf{S}-\mathsf{S}\mathsf{E}\in\CP$.
	\end{enumerate}
	A test at $s\geq2$ is impossible for $b<a$. When $b=a$, one such test is equivalent to $\mathsf{G}\mathsf{S}=\mathsf{S}\mathsf{E}$. Passing at $s\geq2$ implies passing every smaller integer dimension. The conclusion does not require the Choi-space actions to preserve the trace on arbitrary Hermitian operators.
\end{theorem}
\begin{proof}
	By idempotence, with $P=\mathsf{E}\otimes\mathsf{D}_s$,
	\begin{align*}
		(asP-\id)^{-1}&=asP/(as-1)-\id,\\
		\mathsf{C}_s&=\mathsf{S}\otimes\id_{\mathrm{Choi}(Z)}+\mathsf{K}_s\otimes\mathsf{D}_s,\\
		J_{\mathsf{C}_s}&=(sJ_{\mathsf{S}}+J_{\mathsf{K}_s}/s)\otimes\Phi_s\\
		&\quad+(J_{\mathsf{K}_s}/s)\otimes(\one-\Phi_s).
	\end{align*}
	For $s\geq2$, $J_{\mathsf{S}}\geq0$ yields $\mathsf{C}_s\in\CP\iff\mathsf{K}_s\in\CP$. The normalized $\mathsf{C}_s$ preserves the affine channel slice by the preceding observation. For $\widehat{J}\in\mathsf C_X$, each composed deterministic superchannel in \eqref{dyn:eq:superK} has unit-trace output and the same output marginal. Therefore
	\begin{equation}
		\Tr\mathsf{K}_s(\widehat{J})=\lambda_s=\frac{s(b-a)}{as-1},
		\label{dyn:eq:traceonslice}
	\end{equation}
	\begin{equation*}
		\Tr_{Y_1}\mathsf{K}_s(\widehat{J})=\lambda_s\one_{Y_0}/D_Y.
	\end{equation*}
	In particular, CP implies $\lambda_s\geq0$. The following full-rank rigidity replaces global trace preservation: for a CP map $\mathsf{Q}$,
	\begin{align*}
		\Tr \mathsf{Q}(\widehat{J}_{*,X})=0&\Rightarrow \mathsf{Q}(\widehat{J}_{*,X})=0,\\
		0\leq x\leq c_x \widehat{J}_{*,X}&\Rightarrow 0\leq \mathsf{Q}(x)\leq c_x\mathsf{Q}(\widehat{J}_{*,X})=0.
	\end{align*}
	Since $\widehat{J}_{*,X}>0$, the second implication covers all $x\geq0$, hence $\mathsf{Q}=0$ by linearity.
	
	For $a=b$, $\lambda_s=0$ and a passing test gives $\mathsf{K}_s=0$. Composing with $\id-\mathsf{E}$ and $\mathsf{E}$, respectively, yields
	\begin{align*}
		\mathsf{G}\mathsf{S}(\id-\mathsf{E})&=0,\\
		\mathsf{G}\mathsf{S}\mathsf{E}-\mathsf{S}\mathsf{E}&=0.
	\end{align*}
	Thus $\mathsf{G}\mathsf{S}=\mathsf{S}\mathsf{E}$. More generally, for an unbounded passing sequence,
	\begin{align*}
		\mathsf{Q}:=\lim_{s\to\infty}\mathsf{K}_s/s&=-b\mathsf{G}\mathsf{S}(\id-\mathsf{E})\in\CP,\\
		\Tr \mathsf{Q}(\widehat{J}_{*,X})&=\lim_{s\to\infty}\lambda_s/s=0.
	\end{align*}
	Full-rank rigidity gives $\mathsf{Q}=0$, and substitution yields
	\begin{equation*}
		\mathsf{K}_s=\frac{s}{as-1}(b\mathsf{G}\mathsf{S}-a\mathsf{S}\mathsf{E}).
	\end{equation*}
	This proves (ii)$\Rightarrow$(iii). Conversely, (iii) implies $\mathsf{K}_s\in\CP$ for all $s\geq1$, so $\mathsf{C}_s$ is CP and its normalized version represents a physical superchannel. Finally,
	\begin{equation*}
		\mathsf{K}_t=\frac ts\left(\mathsf{K}_s+\frac{a(s-t)}{at-1}\mathsf{K}_s\mathsf{E}\right)\in\CP
		\quad(1\leq t\leq s),
	\end{equation*}
	which gives all smaller tests, including $t=1$.
\end{proof}

\begin{corollary}[Operational higher-order defect bound]\label{dyn:cor:opdef}
	For a Hermiticity-preserving linear supermap $\mathscr{A}:X\to Y$ with Choi action $\mathsf{A}=\mathsf{S}_{\mathscr{A}}$, write
	\begin{equation}
		\|\mathsf{A}\|_{\rm op}=\sup_{Z,\,\mathcal N\in\CPTP(X\otimes Z)}\| (\mathscr{A}\otimes\id_Z)[\mathcal N]\|_\diamond.
	\end{equation}
	The supremum is over arbitrary spectator channel types and physical joint input processes. If a finite test at $s\geq2$ passes, then
	\begin{equation}
		\boxed{\|\mathsf{G}\mathsf{S}(\id-\mathsf{E})\|_{\rm op}\leq\frac{2(b-a)}{b(as-1)}.}
		\label{dyn:eq:opbound}
	\end{equation}
\end{corollary}
\begin{proof}
	For $b>a$, $\lambda_s>0$. By \eqref{dyn:eq:traceonslice} and the marginal identity, $\mathsf{V}=\mathsf{K}_s/\lambda_s$ is CP and maps the channel slice into itself, hence represents a physical superchannel. The same holds for $\mathsf{V}\mathsf{E}$. Using
	\begin{align*}
		\mathsf{K}_s(\id-\mathsf{E})&=-bs\mathsf{G}\mathsf{S}(\id-\mathsf{E}),\\
		\mathsf{G}\mathsf{S}(\id-\mathsf{E})&=-\frac{\lambda_s}{bs}(\mathsf{V}-\mathsf{V}\mathsf{E}),
	\end{align*}
	we get
	\begin{align*}
		\|\mathsf{G}\mathsf{S}(\id-\mathsf{E})\|_{\mathrm{op}}
		&\leq\frac{\lambda_s}{bs}(\|\mathsf{V}\|_{\mathrm{op}}+\|\mathsf{V}\mathsf{E}\|_{\mathrm{op}})\\
		&=\frac{2(b-a)}{b(as-1)},
	\end{align*}
	since every extended output of a deterministic physical superchannel is CPTP and has diamond norm one. For $a=b$ the defect vanishes by the preceding rigidity theorem.
\end{proof}
For the information interpretation of \eqref{dyn:eq:opbound}, a laboratory can supply any joint channel to the superchannel, apply either $\mathscr{G}\mathscr{S}$ or $\mathscr{G}\mathscr{S}\mathscr{E}$, and test the resulting channel once with an arbitrary reference. With equal prior probabilities, the best success probability to identify the alternative is at most
\begin{equation}
	\frac12+\frac{b-a}{2b(as-1)}.
\end{equation}
Indeed the optimal equal-prior discrimination of two channels is $1/2+\|\mathcal N_0-\mathcal N_1\|_\diamond/4$. Thus passing large process-extension tests bounds the operational sensitivity of the processed output to the input information erased by $\mathsf{E}$. For equal weights this sensitivity vanishes exactly after a single two-dimensional spectator test.

\begin{corollary}[Closure and genuine process examples]
	The stable superchannels characterized by item 3 of Theorem~\ref{dyn:thm:superstab} compose with matching intermediate idempotents and weights. They tensor with each other when the chosen composite idempotents tensor and the weight ratios multiply. For a postprocessing superchannel with a nontrivial channel input wire, the strict hierarchy of Proposition~\ref{prop:hierarchy} is realized at the superchannel level as well.
\end{corollary}
\begin{proof}
	Corollary~\ref{cor:generalclosure} uses only idempotence, intertwining and CP order. Its algebraic proof applies to the Choi actions of superchannels, and composition and tensor products preserve their deterministic normalizations. Hence the stable class is closed under those operations with matching idempotents and multiplying ratios.
	
	For strict hierarchy take $\mathcal N:U\to B_0$ with $\dim U\geq2$ and $\mathscr{S}_\eta[\mathcal N]=\mathcal{N}_\eta\mathcal N$. Let $\mathscr{E},\mathscr{G}$ postprocess by the input and output conditional depolarizations of Theorem~\ref{thm:generalstab}. In normalized Choi coordinates the corresponding actions $\mathsf{E},\mathsf{G},\mathsf{S}_\eta$ are $\id_U\otimes\mathcal{E}$, $\id_U\otimes\mathcal{G}$ and $\id_U\otimes\mathcal{N}_\eta$. Hence
	\begin{align*}
		\mathsf{K}_s(\mathsf{S}_\eta)&=\id_U\otimes\mathcal{K}_s(\mathcal{N}_\eta),\\
		\mathsf{K}_s\in\CP&\iff\mathcal{K}_s(\mathcal{N}_\eta)\in\CP\\
		&\iff(n-1)\eta\leq\delta_s\qquad(s\geq2).
	\end{align*}
	For $m>n$ choose $\eta=\delta_S/(n-1)$ for any integer $S\geq2$. The strict decrease of $\delta_s$ for $s\geq2$ gives precisely the passing dimensions $2\leq s\leq S$, and nesting includes $s=1$.
\end{proof}

\section{Exact Semidefinite Formulation for RS}\label{app:rsconversion}
\begin{theorem}[Optimal one-shot fidelity]\label{thm:sdp}
	Let $c=kn-1>0$ and $d\geq2$. Define
	\begin{equation}
		\lo=1-\frac{k(d^2-1)}{d},\qquad \up=\frac{k}{d}.
		\label{eq:bounds}
	\end{equation}
	Then the fidelity in \eqref{eq:fidelity} is given by the SDP
	\begin{align}
		\F(\rho,d)=\max_M\quad &\Tr(\rho M)\nonumber\\
		\text{subject to}\quad&0\leq M\leq\one,\nonumber\\
		&c\lo\one\leq\Lin(M)\leq c\up\one.
		\label{eq:primal}
	\end{align}
	Every feasible $M$ is realized by the channel
	\begin{equation}
		\Gamma_M(X)=\Tr(MX)\Phi_d+\Tr[(\one-M)X]\tau_d.
		\label{eq:channel}
	\end{equation}
\end{theorem}
\begin{proof}
	Define the isotropic twirl
	\begin{equation*}
		\mathcal T_d(Z)=\int_{\mathrm U(d)}(U\otimes\overline U)Z(U\otimes\overline U)^\dagger\,dU.
	\end{equation*}
	Haar invariance and local-unitary covariance imply
	\begin{align*}
		\mathcal T_d^*(\Phi_d)&=\Phi_d,\quad \Lout\mathcal T_d=\mathcal T_d\Lout,\\
		\Lout(\mathcal T_d\Gamma)\Lin&=\mathcal T_d(\Lout\Gamma\Lin)\in\CP.
	\end{align*}
	The two irreducible output sectors give $\mathcal T_d\Gamma=\Gamma_M$ in \eqref{eq:channel}, with $M=\Gamma^*(\Phi_d)$ and $0\leq M\leq\one$. Conversely every such effect defines a CPTP measure-and-prepare channel. Its Choi matrix is
	\begin{equation}
		J_M=M^T\otimes\Phi_d+(\one-M)^T\otimes\tau_d.
		\label{eq:choim}
	\end{equation}
	Since $\Tr_{B'}\Phi_d=\one_{A'}/d$,
	\begin{align*}
		\Lout(\Phi_d)&=(k/d)\one-\Phi_d,\\
		\Lout(\tau_d)&=[(kd-1-k/d)\one+\Phi_d]/(d^2-1).
	\end{align*}
	Put $H=\Lin(M)^T$; then $\Lin((\one-M)^T)=c\one-H$. Consequently
	\begin{equation}
		(\Lin\otimes\Lout)(J_M)=C_1\otimes\Phi_d+C_0\otimes(\one-\Phi_d),
		\label{eq:blocks}
	\end{equation}
	where
	\begin{align*}
		C_1&=(k/d-1)H+(k/d)(c\one-H)\\
		&=cu_d\one-H,\\
		C_0&=(k/d)H+\left(k/d-1/(d^2-1)\right)(c\one-H)\\
		&=(H-c\ell_d\one)/(d^2-1).
	\end{align*}
	Orthogonality of the two sectors and invariance of positive semidefiniteness under transpose give
	\begin{align*}
		(\Lin\otimes\Lout)(J_M)\geq0
		&\iff C_1,C_0\geq0\\
		&\iff c\ell_d\one\leq\Lin(M)\leq cu_d\one.
	\end{align*}
	Finally $\Tr[\Gamma_M(\rho)\Phi_d]=\Tr(\rho M)$, giving \eqref{eq:primal}.
\end{proof}

\begin{remark}[Equivalent error formulation]
	If one uses the coefficient $Q=(\one-M)^T/(d^2-1)$ instead, then $J_M=W\otimes\Phi_d+Q\otimes(\one-\Phi_d)$ with $W=\one-(d^2-1)Q$. In this notation, the error is $(d^2-1)\Tr(\rho Q^T)$, and the constraints are
	\begin{align}
		0&\leq Q\leq\frac{\one}{d^2-1},\\
		\frac{c(d-k)}{d(d^2-1)}\one&\leq\Lin(Q)\leq\frac{ck}{d}\one.
	\end{align}
	In particular, $\Tr_B W+(d^2-1)\Tr_B Q=n\one_A$. The input dimension $n$ cannot in general be replaced by the target dimension $d$.
\end{remark}

\begin{theorem}[Dual SDP]\label{thm:dual}
	Under the assumptions of Theorem~\ref{thm:sdp}, the dual formulation is
	\begin{align}
		\F(\rho,d)=\min_{X,Y,Z\geq0}\quad&\Tr X+c\up\Tr Y-c\lo\Tr Z\nonumber\\
		\text{subject to}\quad&X+\Lin(Y-Z)\geq\rho.
		\label{eq:dual}
	\end{align}
	Both primal and dual optima are attained, and there is no duality gap.
\end{theorem}
\begin{proof}
	For multipliers $X,Y,Z\geq0$, self-adjointness of $\Lin$ gives the Lagrangian on $M\geq0$:
	\begin{align*}
		\mathcal L(M,X,Y,Z)
		&=\Tr X+cu_d\Tr Y-c\ell_d\Tr Z\\
		&\quad+\Tr\{[\rho-X-\Lin(Y-Z)]M\}.
	\end{align*}
	Thus
	\begin{align*}
		\sup_{M\geq0}\mathcal L<\infty
		&\iff X+\Lin(Y-Z)\geq\rho.\\
		\sup_{M\geq0}\mathcal L
		&=\Tr X+cu_d\Tr Y-c\ell_d\Tr Z
	\end{align*}
	under this constraint, and is $+\infty$ otherwise.
	For $0<t<\min\{1,u_d\}$, $M=t\one$ obeys $0<M<\one$ and $c\ell_d\one<ct\one=\Lin(M)<cu_d\one$, since $\ell_d<0$. Slater's condition gives strong duality and dual attainment; the compact primal feasible set gives primal attainment.
\end{proof}

\subsection{Finite search over the target dimension}
\begin{proposition}\label{prop:bounds}
	For every input state $\rho$ and $c>0$,
	\begin{equation}
		\min\{1,k/d\}\leq\F(\rho,d)\leq
		\min\{1,k d_A n/d,k n^2/d\}.
		\label{eq:universal}
	\end{equation}
	In particular, for $0\leq\varepsilon<1$, the supremum in \eqref{eq:yield} is a maximum over
	\begin{equation}
		1\leq d\leq\left\lfloor\frac{k n\min\{d_A,n\}}{1-\varepsilon}\right\rfloor.
		\label{eq:finite}
	\end{equation}
\end{proposition}
\begin{proof}
	The scalar $M=\min\{1,k/d\}\one$ is feasible. For arbitrary feasible $M$, \eqref{eq:identity} and the upper constraint give
	\begin{equation}
		\Tr_B M\leq\frac{kn}{d}\one_A.
		\label{eq:ptbound}
	\end{equation}
	Hence $\Tr(\rho M)\leq\Tr M\leq kd_A n/d$. In a basis of $B$, let $P_j=\one_A\otimes\proj j$. The pinching inequality for $M\geq0$ gives
	\begin{align*}
		M&\leq n\sum_j P_jMP_j\\
		&\leq n(\Tr_B M)\otimes\one_B\leq(kn^2/d)\one.
	\end{align*}
	The first inequality follows from Cauchy--Schwarz on the $n$ vectors $M^{1/2}P_j\ket\psi$ for any $\ket\psi$. Combining with $M\leq\one$ proves \eqref{eq:universal} and bounds the admissible target search range at any fixed error below one.
\end{proof}
For any fixed candidate dimension $d\geq2$, the error requirement is the additional linear constraint $\Tr(\rho M)\geq1-\varepsilon$. Thus \eqref{eq:yield} can be evaluated by a finite family of SDP feasibility tests; the integer dimension is not itself an SDP variable. In fact, for $d\geq2$, $\lo$ decreases and $\up$ decreases with $d$. This alone does not give nesting of the feasible sets, so a finite search is sufficient without assuming monotonicity.

\section{Analytic Examples and Resource-Theoretic Obstructions}
\subsection{Pure product states}
\begin{theorem}\label{thm:product}
	For $n\geq2$ and a normalized pure product input $\rho=\proj{a}_A\otimes\proj{b}_B$,
	\begin{equation}
		\boxed{\F(\rho,d)=\min\{1,(kn-1)/d\}.}
		\label{eq:product}
	\end{equation}
	The expression includes $d=1$.
\end{theorem}
\begin{proof}
	For feasible $M$, let $x=\bra{ab}M\ket{ab}$ and choose $\ket{b_1}=\ket b$ in a Bob orthonormal basis. For $j\ne1$,
	\begin{align*}
		cu_d&\geq\bra{ab_j}\Lin(M)\ket{ab_j}\\
		&=k\sum_i\bra{ab_i}M\ket{ab_i}-\bra{ab_j}M\ket{ab_j}\\
		&\geq kx.
	\end{align*}
	Thus $x\leq\min\{1,c/d\}$. Conversely, for $x_*=\min\{1,c/d\}$ choose $M=x_*\one_A\otimes\proj b$. Then
	\begin{align*}
		0\leq M&\leq\one,\\
		c\ell_d\one\leq0\leq\Lin(M)&=x_*\one_A\otimes(k\one_B-\proj b)\\
		&\leq kx_*\one\leq cu_d\one.
	\end{align*}
	It attains $\bra{ab}M\ket{ab}=x_*$.
\end{proof}

\begin{corollary}[Creation of entanglement from a product state]\label{cor:counter}
	If $kn-1>k$, the RS class contains a channel mapping a pure product state to a maximally entangled state of Schmidt rank greater than $k$.
\end{corollary}
\begin{proof}
	Choose $k<d\leq kn-1$. Theorem~\ref{thm:product} gives the feasible effect $M=\one_A\otimes\proj b$ and
	\begin{align*}
		\Gamma_M(\proj{ab})&=\Phi_d,\\
		\SN(\proj{ab})&=1\leq k<d=\SN(\Phi_d).
	\end{align*}
	Thus the RS condition does not preserve the Schmidt-number-$k$ set.
\end{proof}
For example, take $k=1$, $n=3$, $d=2$, and $M=\one_A\otimes\proj{0}_B$. Then $c=2$, $\lo=-1/2$, $\up=1/2$, and $\Lin(M)=\one_A\otimes(\one_B-\proj{0})$ satisfies
\begin{equation}
	-\one\leq\Lin(M)\leq\one.
\end{equation}
This channel prepares a Bell state from $\ket a\ket0$ with certainty. It is therefore not separability-preserving. In particular, \eqref{eq:RS} cannot be identified with Schmidt-number preservation in general.

\subsection{Maximally mixed states}
\begin{proposition}\label{prop:mixed}
	For $c>0$ and $\rho=\one_{AB}/(d_A n)$,
	\begin{equation}
		\F(\rho,d)=\min\{1,k/d\}.
	\end{equation}
\end{proposition}
\begin{proof}
	Trace the upper inequality in \eqref{eq:primal}:
	\begin{align*}
		c\Tr M&=\Tr\Lin(M)\leq cu_d d_A n,\\
		\Tr[(\one/(d_A n))M]&\leq\min\{1,k/d\}.
	\end{align*}
	The scalar effect $M=\min\{1,k/d\}\one$ attains the bound.
\end{proof}
If $n=1$ and $k>1$, then $\Lin=c\id$, so \eqref{eq:primal} gives the same fidelity $\min\{1,k/d\}$ for every input state.

\subsection{Isotropic and maximally entangled inputs}
Assume now $d_A=n\geq2$. For $0\leq f\leq1$, the isotropic state is
\begin{equation}
	\rho_f=f\Phi_n+(1-f)\frac{\one-\Phi_n}{n^2-1}.
\end{equation}
The covariance of $\Lin$ and the invariance of $\rho_f$ allow the effect $M$ to be isotropically twirled without changing its feasibility or objective value. Thus an optimal effect can be chosen as $M=x\Phi_n+y(\one-\Phi_n)$ with $0\leq x,y\leq1$.
\begin{proposition}[Isotropic-state linear program]\label{prop:iso}
	For the isotropic input $\rho_f$, the SDP reduces to
	\begin{align}
		\F(\rho_f,d)=\max_{x,y}\quad&fx+(1-f)y\nonumber\\
		\text{subject to}\quad&0\leq x,y\leq1,\nonumber\\
		&c\lo\leq a(x,y)\leq c\up,\nonumber\\
		&c\lo\leq b(x,y)\leq c\up,
		\label{eq:iso}
	\end{align}
	where
	\begin{align}
		a(x,y)&=\left(\frac{k}{n}-1\right)x+k\left(n-\frac1n\right)y,\\
		b(x,y)&=\frac{k}{n}x+\left(kn-1-\frac{k}{n}\right)y.
	\end{align}
\end{proposition}
\begin{proof}
	For an isotropically twirled effect $M=x\Phi_n+y(\one-\Phi_n)$,
	\begin{align*}
		\Tr_B M&=[x+(n^2-1)y]\one_A/n,\\
		\Lin(M)&=a(x,y)\Phi_n+b(x,y)(\one-\Phi_n),\\
		\Tr(\rho_f M)&=fx+(1-f)y.
	\end{align*}
	The twirl preserves feasibility by covariance of $\Lin$. The two scalar eigenvalue bounds in \eqref{eq:iso} are therefore exactly \eqref{eq:primal}.
\end{proof}

\begin{theorem}[Maximally entangled inputs]\label{thm:maxent}
	For $d_A=n\geq2$ and $\rho=\Phi_n$,
	\begin{equation}
		\boxed{\F(\Phi_n,d)=\min\{1,n(kn-1)/d\}.}
		\label{eq:maxent}
	\end{equation}
\end{theorem}
\begin{proof}
	With $f=1$ in \eqref{eq:iso},
	\begin{align*}
		cu_d&\geq b(x,y)=(k/n)x+(kn-1-k/n)y\\
		&\geq(k/n)x,
	\end{align*}
	so $x\leq\min\{1,cn/d\}$. Set $y=0$, $x_*=\min\{1,cn/d\}$. Then
	\begin{align*}
		b(x_*,0)&=(k/n)x_*\in[0,cu_d],\\
		a(x_*,0)&=b(x_*,0)-x_*\leq cu_d,\\
		a(x_*,0)&\geq-\max\{0,1-k/n\}\geq-c/2\geq c\ell_d.
	\end{align*}
	Here $n,d\geq2$, $k\geq1$ imply $c/2\geq\max\{0,1-k/n\}$ and $\ell_d\leq-1/2$. Thus the pair is feasible and optimal; $d=1$ is trivial.
\end{proof}

\subsection{Failure of closure under composition}
\begin{proposition}\label{prop:composition}
	The RS class is not closed under composition in general.
\end{proposition}
\begin{proof}
	Take a product state $\rho$ on $\mathbb C^4\otimes\mathbb C^4$, and let $p=4k-1\geq3$, $q=p(kp-1)>p$. By Theorems~\ref{thm:product} and \ref{thm:maxent}, there are $\Gamma_1,\Gamma_2\in\RS_k$ satisfying
	\begin{align*}
		\Gamma_1(\rho)&=\Phi_p,\qquad\Gamma_2(\Phi_p)=\Phi_q,\\
		(\Gamma_2\Gamma_1)(\rho)&=\Phi_q.
	\end{align*}
	If $\Gamma_2\Gamma_1\in\RS_k$, then $\F(\rho,q)\geq1$. But \eqref{eq:product} gives
	\begin{equation*}
		\F(\rho,q)=\frac{4k-1}{q}=\frac pq<1,
	\end{equation*}
	a contradiction.
\end{proof}
These findings show that the RS condition does not define a conventional set of free operations for entanglement or bounded Schmidt number. In particular, the quantity in \eqref{eq:yield} should be understood as a conversion yield, not as an entanglement monotone.

\section{One-Shot Yields and Tensor-Power Behavior for RS}\label{app:rsrates}
For the states in the preceding theorems, the exact one-shot yields are immediate. If $n\geq2$ and $0\leq\varepsilon<1$, then
\begin{align}
	\E^{(1),\varepsilon}(\proj{ab})
	&=\log_2\left\lfloor\frac{kn-1}{1-\varepsilon}\right\rfloor,\label{eq:prodE}\\
	\E^{(1),\varepsilon}(\Phi_n)
	&=\log_2\left\lfloor\frac{n(kn-1)}{1-\varepsilon}\right\rfloor,\label{eq:maxE}\\
	\E^{(1),\varepsilon}(\one/(d_A n))
	&=\log_2\left\lfloor\frac{k}{1-\varepsilon}\right\rfloor.
\end{align}
We can also study a tensor-power regularization without assuming closure of the operation class. For definiteness, hold the positive integer $k$ fixed as the copy number $N$ increases and apply $\Lin$ to the entire input system $B^N$ (so that its dimension is $n^N$). Define
\begin{equation}
	\mathcal R_k(\rho)=\lim_{\varepsilon\downarrow0}\limsup_{N\to\infty}
	\frac{1}{N}\E^{(1),\varepsilon}(\rho^{\otimes N}).
	\label{eq:rate}
\end{equation}
For general states this is a limsup-based conversion rate, and no coding theorem or existence of an ordinary limit is asserted. For the three families above, the inner limit exists, and \eqref{eq:prodE}--\eqref{eq:maxE} yield, for $n\geq2$,
\begin{align}
	\mathcal R_k(\proj{ab})&=\log_2 n,\\
	\mathcal R_k(\Phi_n)&=2\log_2 n,\\
	\mathcal R_k(\one/(d_A n))&=0.
\end{align}
Here $\Phi_n^{\otimes N}$ is locally unitarily equivalent to $\Phi_{n^N}$. The nonzero rate for pure product inputs and the doubling of the conventional maximally entangled-state rate are further manifestations of the absence of resource preservation. These formulas rely on the specified fixed-$k$ scaling, rather than a tensor-product closure property of the channel class.
\end{document}